\documentclass[11pt,a4paper]{article}
\usepackage[margin=28mm,top=28mm,bottom=29mm,headheight=14pt,headsep=7mm]{geometry}
\usepackage{amsmath,amssymb,amsthm,mathtools}
\usepackage{booktabs,needspace,microtype}
\usepackage[font=small,labelfont=bf,labelsep=period,position=top]{caption}
\usepackage{fancyhdr,xcolor}
\usepackage{xurl}
\usepackage{hyperref}
\definecolor{linkink}{RGB}{20,65,103}
\hypersetup{pdftitle={Segment Lengths in Query-Optimal Exact Quantum Algorithms},
  pdfauthor={Guoliang Xu, Haoyu Ren, Zhengyuan Liu, Yafei Zhang, Jiasheng Zhang},pdflang={en-US},pdfdisplaydoctitle=true,
  colorlinks=true,allcolors=linkink,bookmarksnumbered=true,bookmarksdepth=2}
\newtheoremstyle{paper}{6pt plus 2pt minus 2pt}{6pt plus 2pt minus 2pt}{\normalfont}{}{\normalfont\bfseries}{.}{.5em}{}
\theoremstyle{paper}

\makeatletter
\renewenvironment{proof}[1][\proofname]{%
  \par\pushQED{\qed}%
  \normalfont\topsep 6pt plus 3pt\relax
  \trivlist
  \item[\hskip\labelsep\normalfont #1\@addpunct{.}]\ignorespaces
}{\popQED\endtrivlist\@endpefalse}
\makeatother
\newtheorem{theorem}{Theorem}
\newtheorem{lemma}{Lemma}
\newtheorem{proposition}{Proposition}

\newcommand{\eqgoto}[1]{\hyperref[eq:#1]{\mbox{(\ref*{eq:#1})}}}
\newcommand{\ket}[1]{\lvert #1\rangle}

\newcommand{\arx}[1]{\href{https://arxiv.org/abs/#1}{\mbox{arXiv:#1}}}
\newcommand{\doi}[1]{\href{https://doi.org/#1}{\nolinkurl{doi:#1}}}
\AddToHook{env/equation/begin}{}
\AddToHook{env/equation/begin}{%
  \setlength{\abovedisplayskip}{7pt plus 2pt minus 2pt}%
  \setlength{\belowdisplayskip}{7pt plus 2pt minus 2pt}}
\begin{document}

\title{\LARGE\bfseries Segment Lengths in Query-Optimal\\[3pt] Exact Quantum Algorithms}
\author{Guoliang Xu\textsuperscript{1,*}, Haoyu Ren\textsuperscript{2}, Zhengyuan Liu\textsuperscript{1}, Yafei Zhang\textsuperscript{1}, Jiasheng Zhang\textsuperscript{3}}
\date{}
\makeatletter
\renewcommand{\@maketitle}{%
  \begingroup
  \centering
  \vspace*{1.2em}%
  {\@title\par}
  \vspace{0.9em}
  {\large\@author\par}
  \vspace{0.3em}
  {\small \textsuperscript{1}School of Software\qquad \textsuperscript{2}School of Food and Drug\par
   \textsuperscript{3}School of Artificial Intelligence\par
   Luoyang Normal University, Luoyang 471934, China\par}
  {\small \textsuperscript{*}Corresponding author\quad \href{mailto:xu1guo2liang@foxmail.com}{\texttt{xu1guo2liang@foxmail.com}}\par}
  \vspace{0.8em}
  \endgroup}
\makeatother
\maketitle

\begin{abstract}

The exact version of Deutsch's algorithm computes the parity of two bits in one query.
Three calls on disjoint pairs give an optimal test for even parity on six bits.
If we also reject the two constant strings, the three pairwise XORs no longer suffice, yet the exact quantum query complexity remains three.
We prove that the modified test requires exactly four queries if only classical information passes between queries.
The modified test is $F_3$, where $F_m$ accepts exactly the $2m$-bit strings of weight $m\pm1$ for $m\ge2$.
A reset discards all quantum information and retains only a classical record.
Requiring a reset between consecutive queries raises the known minimum of $m$ queries to $m+1$ for $m\ge3$ and leaves it unchanged for $m=2$.
Resets divide a run into segments. Let $L$ be the number of queries in the longest segment.
Among exact algorithms using at most $m$ queries, the minimum worst-case value of $L$ is $m-1$ for $2\le m\le11$ and $m$ thereafter.
This holds whether each length is fixed at segment entry or chosen adaptively.
In every query-optimal algorithm for $F_m$, each accepting path uses all $m$ queries.
We characterize the distributions of ordered segment lengths attainable by adaptive resets on uniformly random accepting inputs.
For $m\ge12$, adaptivity reduces the minimum mean of $L$ on these inputs from $m$ to $4\ln m+O(1)$.
On the uniform Boolean cube, with early termination allowed under both rules, the minimum falls from $4m/5+O(1)$ to $2m/15+O(1)$.
The ratio of the adaptive to the fixed-length minimum on the cube thus tends to $1/6$.

\end{abstract}

\section{Introduction}\label{sec:intro}
Deutsch's problem asks whether a Boolean function on one bit is constant or balanced.
The exact version of Deutsch's algorithm computes the exclusive OR (XOR) of the two function values with one query~\cite[Section~2]{CEMM}.
Applied to $m$ disjoint pairs, it determines the parity of $2m$ bits in $m$ queries, which is optimal~\cite[arXiv v3, Proposition~6.4]{BBCMW}.
The algorithm can measure each XOR immediately and combine the results classically.
If we modify the six-bit even-parity test to reject $000000$ and $111111$, it accepts exactly the inputs of weights two and four.
On the pairs $(1,2),(3,4),(5,6)$, the inputs $000000$ and $110000$ give identical XORs but now require different answers.
This leaves open whether a different sequence of three one-query procedures could succeed. In a 2013 blog post, M\=aris Ozols~\cite[Open questions]{Ozols} asked whether three quantum multiple-choice questions (MCQs) could solve the modified problem exactly.
Each MCQ prepares a fresh state, makes one phase query, applies a unitary and measures in the computational basis.
Only the classical record passes to the next MCQ.

\Needspace{4\baselineskip}
With three unrestricted queries, the solver of Montanaro, Jozsa and Mitchison~\cite[arXiv v2, Appendix~A, Sections~A.2 and~A.3]{MJM} reported success probabilities above $0.999$ for both the modified six-bit test and $\operatorname{EXACT}^5_{3,4}$.
These estimates cannot certify exactness. The five-bit test for weights three and four requires four queries even without a measurement restriction~\cite[v1, Theorem~1.1]{XuFive}.
Let $Q_E(f)$ denote the minimum worst-case number of quantum queries needed to compute $f$ with certainty.
An exact solution for the six-bit test follows from a result for the family
$F_m=\operatorname{EXACT}^{2m}_{m-1,m+1}$, which accepts the $2m$-bit inputs of weight $m\pm1$ for $m\ge2$.
Ambainis, Iraids and Nagaj~\cite[arXiv v2, Theorem~2]{AIN} proved $Q_E(F_m)=m$, settling the gap-two case of the conjecture in~\cite[TQC version, Section~5]{AIS}.\footnote{The family attains the bound $Q_E(f)\ge\lceil n/2\rceil$ for nonconstant total symmetric Boolean functions. Xu, Xue, Zhang and Wu~\cite[v1, Corollary~3.11]{XXZW} submitted a proof to arXiv on December~6, 2026, and Ye, Huang, Li and Zheng~\cite[v1, Corollary~1.2]{YHLZ} on December~8, 2026.}
In particular, the six-bit test is $F_3$ and $Q_E(F_3)=3$.

Full measurement after each query leaves only classical information between queries.
Ambainis, Iraids and Nagaj~\cite[arXiv v2, Section~4]{AIN} reported numerical evidence that this restriction can increase the optimal query count for some two-weight functions and proposed studying its limitations.
For $F_m$, their construction in~\cite[arXiv v2, Section~3.4.1]{AIN} permits full measurement with at most $m+2$ queries.
If the first measurement identifies an unequal pair, they delete it and recurse. Otherwise an ancilla measurement rules out one target weight.
Appending two zeros or two ones then reduces the test to balance on at most $2(m+1)$ bits, solvable in at most $m+1$ more queries~\cite[TQC version, Theorem~2 and Corollary~3]{AIS}.
We prove that full measurement requires exactly $m+1$ queries for $m\ge3$ and two for $m=2$.
For $F_3$ this \hyperref[proof:six]{rules out three MCQs}, answering Ozols's question. The four MCQs in Section~\ref{ex:direct} use only the six input addresses.
For $F_3$, three queries suffice if full measurement is required only between the second and third queries (Theorem~\ref{th:curve}).
After two queries the algorithm can discard all quantum information and, if needed, prepare a fresh state from the classical record alone.
Such resets divide a run into segments.

Limited coherence motivates the use of shorter quantum subroutines~\cite[arXiv v2, Sections~I and~II.A]{MMO}.
We ask how short the longest segment can be while retaining the optimal query count $m$.
We measure its length $L$ in queries. Physical circuit depth and elapsed time also depend on oracle implementation, intermediate operations and feedback.
Under the fixed-length rule, the algorithm chooses each length at segment entry, possibly using past records and fresh randomness.
The adaptive rule also allows outcomes within a segment to trigger a reset.
Both rules allow partial measurements, feedback and early termination but require exactness on every input.
We minimize the worst-case $L$ and its means $\mathbb E_{\mathcal A}L$ and $\mathbb E_{\mathrm{unif}}L$ for uniform inputs on the accepting set $\mathcal A$ and the full cube, respectively.
For $F_3$, two adaptive strategies attain the minimum mean $11/8$ on $\mathcal A$ with worst-case lengths two and three (Table~\ref{tab:comparison}).
Table~\ref{tab:timing} compares the minima for $m\ge12$.

\begin{table}[htbp]
\caption{Minima for exact $m$-query algorithms for $F_m$ with $m\ge12$. Entries with $O(1)$ are asymptotic. The last column gives the limiting ratio of the adaptive to the fixed-length minimum.}\label{tab:timing}
\begin{tabular*}{\linewidth}{@{\extracolsep{\fill}}lccc@{}}
\toprule
Objective & \shortstack{Length fixed at\\segment start} & \shortstack{Adaptive\\resets} & \shortstack{Limiting\\ratio}\\
\midrule
Worst-case $L$ & $m$ & $m$ & $1$\\
$\mathbb E_{\mathcal A}L$ & $m$ & $4\ln m+O(1)$ & $0$\\
$\mathbb E_{\mathrm{unif}}L$ & $4m/5+O(1)$ & $2m/15+O(1)$ & $1/6$\\
\bottomrule
\end{tabular*}
\end{table}

\Needspace{6\baselineskip}
Every accepting path of an exact $m$-query algorithm for $F_m$ uses all $m$ queries.
For $m\ge12$, some accepting path has $L=m$ (proof of Theorem~\ref{th:curve}).
If the first length is chosen before querying, \hyperref[firstcommit]{conditioning on any prescribed value of positive probability} preserves exactness. Such a path must exist for each value, forcing the first length to be $m$.
Adaptive resets leave the worst-case optimum unchanged but lower the minimum mean on $\mathcal A$ from $m$ to $4\ln m+O(1)$.
On the full cube, early rejection can shorten runs under either rule. Both minima grow linearly, and their ratio (adaptive to fixed) tends to $1/6$.
The same adaptive strategy minimizes the mean on $\mathcal A$ (Theorem~\ref{th:tail}) and on the full cube (Proposition~\ref{prop:cube}).
With at least three queries left, it separates part of the unequal-pair component after the first query and tests for that part.
On success it reads the pair label, resets, deletes the pair and recurses. Otherwise it finishes in the same segment.
The base case uses two separately measured XORs. The strategy stops at the first rejection flag.

Several bounded-error models limit the queries per quantum subroutine (see~\cite[arXiv v2, Section~II.A]{MMO} and~\cite[Section~2]{AGK}).
For example, Sun and Zheng~\cite[Section~1.1]{SZ} impose such a limit at each node of a hybrid decision tree and minimize the worst-case total.
We fix that total at $Q_E(f)$ and optimize the longest segment.
Even our fixed-length rule allows earlier outcomes to determine the next length, whereas periodic dephasing acts on the entire memory at fixed query intervals~\cite[arXiv v2, Section~3.1, Model~3]{HLS}.
Ambainis and de Wolf~\cite[Section~2]{AW} average the total number of queries before termination. We average the length of the longest segment in each run.

After defining the model in Section~\ref{sec:model}, we characterize the laws of segment sequences under adaptive resets on uniform accepting inputs in Section~\ref{sec:mass}.
The joint law of the first length and $L$ need not determine feasibility. The criterion bounds a weighted sum of next-length probabilities at each positive-probability prefix with at least two queries left.
For necessity we group paths by their next reset and track the harmonic components of their amplitudes.
We use the next two queries to constrain the amplitude at a reset. The last gap therefore needs a separate bound.
For sufficiency we adapt the pair measurement of~\cite[arXiv v2, Section~3.3]{AIN} to control the reset probability. Deleting an unequal pair preserves the answer and permits recursion.
Section~\ref{sec:upper} combines this criterion with a fully measured algorithm to settle the worst case.
Section~\ref{sec:cost} optimizes the mean and threshold probabilities on $\mathcal A$, then obtains the full-cube mean by comparing first crossings under the two distributions.

\Needspace{6\baselineskip}
\section{Preliminaries}\label{sec:model}
We define the two reset rules and explain how to average the longest segment length.

\subsection{Exact queries and resets}\label{sub:rules}
We specify how to count queries and what a reset retains. For $x\in\{0,1\}^n$ satisfying any stated promise, write $[n]=\{1,\ldots,n\}$ and $z_i=(-1)^{x_i}$ for $i\in[n]$.
The phase oracle acts as $O_x\ket{i,w}=z_i\ket{i,w}$, where $w$ indexes a workspace basis.
Unless stated otherwise, we allow a dummy address $0$ with $z_0=1$. Interference between addresses $0$ and $i$ reveals $x_i$ in one query.
Sums over input signs exclude address $0$.
One application of $O_x$ to a single address register counts as one query, even when orthogonal labels control the choice of address.
We assume no separate controlled oracle. Independent oracle applications count separately even in parallel.

Between queries we allow arbitrary input-independent operations, including unitaries and partial measurements with classical feedback and retention of the residual state.
Protocols use finite workspace and finitely many operations, outcomes and queries.
Classical random choices have finite support. Together with the measurement outcomes they determine the classical record of a computation path.
An exact algorithm outputs $f(x)$ with certainty for every input in the domain.
Throughout, a path on a given input is understood to have positive probability on that input.
The query complexity of the algorithm is the maximum number of queries over all inputs in the domain and all such paths.
A $T$-query algorithm makes at most $T$ queries on each path. The minimum such $T$ for exact computation is $Q_E(f)$.

\Needspace{4\baselineskip}
A partial measurement alone need not end a segment.
A reset discards all quantum systems and prepares the next state from the classical record alone.
No coherent label or shared entanglement survives.
At each history $h$, the measurement effects for reset, continuation without reset and termination sum to $I$.
A reset with outcome $j$ extends the record to $(h,j)$ and acts as
$\rho\mapsto\operatorname{tr}(E_{h,j}\rho)\,\sigma_{h,j}$,
where $0\preceq E_{h,j}\preceq I$ and the density operator $\sigma_{h,j}$ depends only on $(h,j)$.
For normalized $\rho$, the trace of this unnormalized output is the probability of $j$.
For the corresponding characterization of entanglement-breaking channels, see~\cite[arXiv v2, Theorem~4]{HSR}.
The algorithm cannot access the purifying environments used in the proof.

\Needspace{5\baselineskip}
\subsection{Segment lengths and input distributions}\label{sub:defs}
We measure a segment by its query count. A gap is the interval between consecutive queries. A reset defines a segment boundary, counted at most once per gap.
On a path using $t>0$ queries, the actual segment lengths $l_1,\ldots,l_k$ are positive integers summing to $t$, and $L=\max_a l_a$.
For example, $(3)$ and $(2,1)$ both use three queries but have $L=3$ and $L=2$, respectively.
A zero-query path has the empty sequence and $L=0$. Its output is independent of the input, so exactness excludes it for nonconstant functions.
Under the fixed-length rule, the algorithm chooses a positive length at segment entry, possibly using the record and fresh randomness.
The prescribed length cannot exceed the number of queries left. Only termination can shorten the segment.
At the prescribed length the algorithm must reset before making another query.
Under the adaptive rule, an outcome within a segment may trigger an earlier reset followed by further queries.
The rules coincide under full measurement, which requires a reset between consecutive queries ($L\le1$).

If a $T$-query algorithm stops after $1\le t<T$ queries, we append $T-t$ ones.
The padded sequence sums to $T$ and preserves $L$. Its boundaries are the partial sums strictly between $0$ and $T$.
Those at or after $t$ are formal and add no reset or query.
For $T=2$, rejecting halfway through a two-query segment gives $(1)$, padded to $(1,1)$ with $L=1$. Executing both queries gives $(2)$ with $L=2$.
We use padded sequences by default. Dummy queries on terminated paths in Section~\ref{sub:harmonics} affect neither the actual query count nor $L$.

Fix a reset rule, adaptive by default. For integers $q\ge1$ let $Q^{\mathrm{seg}}_q(f)$ be the minimum worst-case number of queries for exact computation subject to $L\le q$.
For integers $T\ge0$ let $D_T(f)$ be the minimum worst-case value of $L$ among exact $T$-query algorithms.
We set $\min\varnothing=\infty$.
Under the same rule and with the same resources, $D_T(f)\le q$ if and only if $Q^{\mathrm{seg}}_q(f)\le T$.
Each inequality requires a single exact algorithm satisfying both bounds on every path of positive probability for every legal input.
Thus $D_T(f)$ is nonincreasing in $T$. Write $D_{\mathrm{opt}}(f)=D_{Q_E(f)}(f)$.

Since $Q_E(F_m)=m$, we have $D_{\mathrm{opt}}(F_m)=D_m(F_m)$.
For $n=2m$ put $v=m-|x|=\tfrac12\sum_{i=1}^{2m}z_i$. The accepting set is $\mathcal A=\{x:F_m(x)=1\}=\{x:|v|=1\}$.
The subscripts $\mathcal A$ and $\mathrm{unif}$ denote the uniform distributions on $\mathcal A$ and on the full cube, respectively. A subscript $x$ fixes the input.
Probabilities and expectations include all measurement outcomes and classical randomness.
Exactness is required on the entire cube under either distribution.
Unless stated otherwise, Sections~\ref{sec:mass} and~\ref{sec:cost} use exact $m$-query algorithms for $F_m$ with adaptive resets and take function inner products and norms on uniform $\mathcal A$.
A record with unnormalized amplitude $f$ has probability $\|f(x)\|^2$ on $x$, using the Euclidean norm. Its mass is $\mathbb E_{\mathcal A}\|f(x)\|^2$. Masses add over orthogonal records.

\Needspace{8\baselineskip}
\section{Feasible distributions of segment lengths}\label{sec:mass}
We characterize the distributions of segment sequences attainable on uniformly random accepting inputs by exact $m$-query algorithms for $F_m$ with adaptive resets.
We state a prefix criterion, prove necessity by tracking mass and realize each feasible law by an algorithm exact on the whole cube.

\subsection{The prefix criterion}\label{sub:principle}
We test the conditional distribution of the next length given the completed lengths.
We call a segment boundary a split. Every accepting path uses all $m$ queries (Section~\ref{sub:harmonics}), so every split on such a path is an actual reset.
Consider a distribution on ordered sequences of positive integers summing to $m$.
Fix a positive-probability prefix $\pi$ of completed lengths leaving $N=m-\sum_i\pi_i\ge1$ queries. The empty prefix leaves $N=m$.
Given $\pi$, let $f_R$ be the probability that the next segment leaves $R$ queries, $0\le R<N$.
For an algorithm, $f_R=\Pr_{\mathcal A}(l_{\mathrm{next}}=N-R\mid\pi)$ averages over all records giving $\pi$.
For $N\ge3$, $R=N-1$ means a split after one query and $R=1$ a split at the last gap.
At $N=2$ these gaps coincide. In all cases $R=0$ means no further split.
The weight of a split depends on the number of queries remaining.
For $N\ge1$, taking empty sums as zero, put
\begin{equation}\label{eq:1}
 \rho_2(N)=\sum_{a=2}^N\frac1{a^2-1}
=\frac34-\frac{2N+1}{2N(N+1)},\qquad A_N=1-\rho_2(N) .
\end{equation}
Thus $A_{N-1}-A_N=1/(N^2-1)>0$ for $N\ge2$.

\Needspace{8\baselineskip}
\begin{theorem}[Feasible distributions of complete segment sequences]\label{th:history}
A distribution on segment sequences is attainable on uniformly random accepting inputs by an exact $m$-query algorithm for $F_m$ with adaptive lengths if and only if, at every positive-probability prefix with $N\ge2$ queries left, including the empty prefix,
\begin{equation}\label{eq:23}
       \sum_{R=2}^{N-1} A_R f_R + \tfrac13 f_1 \le A_N,
       \qquad \sum_{R=1}^{N-1} f_R \le 1 .
\end{equation}
Here $A_N$ is given by \eqgoto{1}. If $N=1$, the last segment has length one.
\end{theorem}

The second inequality is equivalent to $f_0\ge0$.
The first assigns weight $A_R$ to a split leaving $R\ge2$ queries. At the last gap the weight is $1/3$, even though $A_1=1$.
For $N=2$ it holds automatically since $f_1/3\le1/3<A_2$.
The necessary bound concerns the average over $\mathcal A$, without a pointwise assertion.
For six bits, $A_2=2/3$ and $A_3=13/24$ give $2f_2+f_1\le13/8$ at the empty prefix.
Thus the probability $f_2$ of a reset after one query is at most $13/16$.
Full measurement would require $f_2=1$, since every accepting path uses all three queries.
Equal probabilities for $(1,2)$ and $(3)$ are feasible, since $2f_2+f_1=1$ and the only later test has $N=2$.

The test at the empty prefix alone does not suffice.
For $m=4$, consider two distributions giving $(4)$ probability $1/2$. The first assigns the rest to $(1,1,2)$ and the second to $(1,2,1)$.
They agree on the joint distribution of the first length and $L$. Both pass the test at the empty prefix since $A_3/2=13/48<A_4=19/40$.
After $(1)$, three queries remain. The suffix $(1,2)$ requires $f_2=1$, exceeding $13/16$, whereas $(2,1)$ requires $f_1=1$, allowed since $1/3<A_3$.
All later tests are automatic, so only the second distribution is attainable.

Fix a positive-probability prefix with $N\ge2$ queries left. Group its accepting paths by the next split, if any.
Before the final query the prefix contributes type~I mass (defined below) equal to $A_N$ times its probability.
A group of mass $w$ contributes $wA_R$ for $R\ge2$, at least $w/3$ for $R=1$ and a nonnegative amount for $R=0$.
Summing and dividing by the prefix probability gives \eqgoto{23}.

\Needspace{5\baselineskip}
\subsection{Harmonic degrees and mass evolution}\label{sub:harmonics}
To bound the type~I mass before the last query, we track how each query redistributes mass between harmonic degrees.
Purify all operations, keeping orthogonal labels for environments, outcomes and halt flags.
Align paths by query number, using dummy queries on terminated paths (Section~\ref{sub:defs}). Between queries a single input-independent isometry implements the operations controlled by the classical record.
At a reset, take eigenpairs $(\lambda_a,e_a)$ of $E_{h,j}$ and $(\mu_b,s_b)$ of $\sigma_{h,j}$ with $\lambda_a\mu_b>0$.
The resulting Kraus operators $\sqrt{\lambda_a\mu_b}\ket{s_b}\langle e_a|$ have rank one.
Refine the record by $a,b$ and by indices in fixed orthonormal bases of the discarded environments.
On each refined record the state is $\alpha(x)\ket{s_b}$, with all input dependence in the unnormalized scalar $\alpha(x)$.
The controller sees only $(h,j)$. Orthogonal copies prevent interference between records while preserving coherence within a record.

\Needspace{5\baselineskip}
The query bound and parity together force a single Fourier degree for accepting amplitudes.
Write $\chi_T(z)=\prod_{i\in T}z_i$ and $\widehat g(T)=\mathbb E_{\mathrm{unif}}[g\chi_T]$.
Each query raises degree by at most one~\cite[arXiv v3, Lemma~4.1]{BBCMW}, so final amplitudes have degree at most $m$.
For the final state $\Psi_{\rm fin}$ and accepting projector $\Pi$, exactness gives $\Pi\Psi_{\rm fin}=\mathbf1_{\mathcal A}\Psi_{\rm fin}$.
Both accepting layers have the same parity, so any $g$ vanishing outside $\mathcal A$ satisfies $\chi_{[n]}g=(-1)^{m-1}g$, or equivalently
$\widehat g([n]\setminus T)=(-1)^{m-1}\widehat g(T)$.
Since $n=2m$, $|T|$ and $n-|T|$ are both at most $m$ only if $|T|=m$.
Hence every nonzero accepting coordinate has pure degree $m$.
Early acceptance is impossible, since the accepting amplitudes of an early record would have degree below $m$ even after padding.
Suppose that just before a query a refined record uses only address $i\in[n]$ whenever it occurs. Its final accepting coordinates have the form $z_i p(x)$ with $\deg p\le m-1$.
Removing $z_i$ preserves the support, so $p=0$.
The record may be hidden, but its label must remain orthogonal. Addresses that can still interfere cannot be separated this way.

At any stage after $t$ queries, let $\Psi_t(x)$ denote the state and $V_x$ the remaining isometry.
Since $V_x\Psi_t=\Psi_{\rm fin}$ and $V_x^*V_x=I$, we have $V_x^*\Pi\Psi_{\rm fin}(x)=\mathbf1_{\mathcal A}(x)\Psi_t(x)$.
Only the $m-t$ oracle adjoints can lower the minimum Fourier degree from $m$, each by at most one.
Hence $\mathbf1_{\mathcal A} f$ has no terms of degree below $t$ for any coordinate $f$ of $\Psi_t$.
Thus for $\deg g<t$, $\mathbb E_{\mathcal A}[\overline g f]=(2^n/|\mathcal A|)\mathbb E_{\mathrm{unif}}[\overline g\,\mathbf1_{\mathcal A} f]=0$.
Let $\mathcal P_t$ be the restrictions to $\mathcal A$ of multilinear polynomials of degree at most $t$, with $\mathcal P_{-1}=0$.
The forward bound $\deg f\le t$ now gives $f|_{\mathcal A}\in\mathcal E_t=\mathcal P_t\ominus\mathcal P_{t-1}$.
For $t<m$, a dummy-address component is unchanged by the next query, so on $\mathcal A$ it lies in $\mathcal E_t\cap\mathcal E_{t+1}=\{0\}$.

Let $\mathcal H_j$ be the span of products of $j$ sign differences on disjoint pairs.
For the underlying results on a single slice, see~\cite[journal version, Theorems~9 and~15]{Filmus} and~\cite[arXiv v5, Theorems~3.10 and~6.1]{FM}. On the two accepting layers we obtain, for $0\le t<m$,
\begin{equation}\label{eq:6}
             \mathcal E_t=\mathcal H_t\oplus v\mathcal H_{t-1},
       \qquad \mathcal H_{-1}=0 ,
\end{equation}
where the spaces are restricted to $\mathcal A$.
The term $v\mathcal H_{t-1}$ for $t\ge1$ has harmonic degree $t-1$ but first occurs at polynomial degree $t$.
For instance, $v$ is constant on each layer but orthogonal to constants on their union.
On the cube, a polynomial of degree at most $t$ is a sum of terms $h_j p(v)$ with $h_j\in\mathcal H_j$ and $j+\deg p\le t$.
Distinct harmonic degrees are orthogonal on each layer, and for $h=\sum_{|T|=j}c_T\chi_T\in\mathcal H_j$,
\begin{equation}\label{eq:layer-norm}
 \mathbb E_{|x|=w}|h|^2
 =4^j\binom{n-2j}{w-j}\binom nw^{-1}\sum_T|c_T|^2 ,
\end{equation}
where an out-of-range binomial coefficient is zero.
The factor is positive exactly when $j\le\min(w,n-w)$, so restriction to either accepting layer is injective for $j\le m-1$.
Appendix~\ref{app:norm} proves these facts and \eqgoto{6}.

\Needspace{5\baselineskip}
After $0\le t<m$ queries, the next query multiplies the amplitude at address $i\in[n]$ by $z_i$.
To isolate $z_i$, use a harmonic basis on the other $2m-1$ signs, orthogonal in coefficient space.
For a basis element $h$ of degree $j$, put $M=m-j$.
The input and output on $\mathcal A$ lie in $\mathcal E_t$ and $\mathcal E_{t+1}$, respectively. This leaves two types of orthogonal input components (Appendix~\ref{app:norm}). The mass fractions refer to harmonic degrees on all $2m$ signs.
\begin{enumerate}
\item Type I. For $j=t$ the input is a multiple of $h$.
A fraction $1/M^2$ of its mass stays at degree $t$ and the rest moves up one degree.
For $t=m-1$, $M=1$ and all mass stays at degree $t$.
\item Type II. For $j=t-1$ the input is a multiple of $h(v-z_i/M)$.
A fraction $1-1/M^2$ of its mass is at degree $t-1$ and the rest at degree $t$.
After the query all of it is at degree $t$.
\end{enumerate}

\Needspace{4\baselineskip}
\begin{lemma}[Type II mass of all descendants]\label{lem:mass}
At time $0\le t_0\le m-2$, select histories using classical records and any orthogonal refinement labels then present.
Keep these labels orthogonal throughout the computation.
If the selected mass $w$ lies entirely at harmonic degree $t_0$, the descendants have type~II mass $w\rho_2(m-t_0)$ before the final query.
In particular, the total type~II mass is $\rho_2(m)$.
\end{lemma}
\begin{proof}
For records supported at harmonic degree $t_0$ after $t_0$ queries, summing over addresses gives the type~II mass of all their descendants just before the final query.
Let $P$ project onto the histories selected at time $t_0$.
Each subsequent isometry $V$ preserves label copies, so $VP=P'V$, where $P'$ projects onto all descendants of the selection.
We track their unnormalized mass without revealing the labels to the controller.
Postselecting a future outcome need not yield a valid algorithm.
After $t$ queries, $t_0\le t\le m-1$, let $K=m-t$ be the number left.
We write $b_{K+1}$ for the descendants' type~II mass at the next query input. Thus $b_2$ corresponds to one remaining query.
With $N=K+1$, the parameter $M=m-j$ equals $N-1$ for type~I and $N$ for type~II.
Type~I has mass $w-b_N$. Only type~II contributes to degree $t-1$, with mass $(1-N^{-2})b_N$.
Initially $b_{m-t_0+1}=0$ by the single-degree hypothesis.

For $t\le m-2$, track degree $t$ across the query.
It receives all of $b_N$ and a fraction $1/(N-1)^2$ of the type~I mass.
Fixed isometries preserve this mass. Since $t$ is the lower degree at the next query input, we obtain for $N\ge3$
\begin{equation}\label{eq:7}
 (1-(N-1)^{-2})b_{N-1}
  =b_N+(w-b_N)/(N-1)^2,\qquad
 b_{N-1}=b_N+\frac{w}{(N-1)^2-1} .
\end{equation}
For $K_0=m-t_0$ and $1\le K\le K_0$, iteration gives $b_{K+1}=w\sum_{a=K+1}^{K_0}(a^2-1)^{-1}=w(A_K-A_{K_0})$.
Thus $b_2=w\rho_2(m-t_0)$. Taking all histories at $t_0=0$ gives the total $\rho_2(m)$.
Only this closed form requires zero initial type~II mass. After removing a split group, \eqgoto{7} still applies to the retained histories with their own mass $w$ and incoming type~II mass.
\end{proof}

Type~II contributes to both harmonic degrees.
For $m=3$ without resets, $b_3=1/8$ after the first query and $b_2=11/24$ before the last.
The corresponding masses at the lower degree are $(1-3^{-2})b_3=1/9$ and $(1-2^{-2})b_2=11/32$.
With one query left ($N=2$), type~II mass $b$ contributes $3b/4$ at the lower degree. All type~I mass $w-b$ lies at the higher degree.
The root's descendants thus have type~I mass $A_m=1-\rho_2(m)$ before the final query.
For each type, mass adds over disjoint groups of records kept orthogonal through the final query.
Grouping paths after a prefix by their next boundary, if any, counts each path once.
Arbitrary coherent projections need not admit separate exact continuations.

\Needspace{6\baselineskip}
\subsection{Restrictions at a reset}\label{sec:obst}
We derive separate mass bounds for early resets and resets at the last gap.
At a reset the state for each refined record is a scalar amplitude times a fixed vector. If at least two queries remain, the next two force the single harmonic degree required by Lemma~\ref{lem:mass}.

\Needspace{4\baselineskip}
\begin{lemma}[Restriction on an individual record]\label{lem:early} Suppose an algorithm computes $F_m$ exactly with $m$ queries. At a boundary after query $t$, $1\le t\le m-2$, the amplitude of each refined record agrees on $\mathcal A$ with some $h\in\mathcal H_t$. Together with Lemma~\ref{lem:mass}, this rules out a common boundary after query $t$.\end{lemma}
\begin{proof}
Appendix~\ref{app:early} proves the single-record assertion by examining the next two queries.
In \eqgoto{6} the moments $\mathbb E_{\mathcal A}[\alpha v\chi_R]$, $|R|=t-1$, detect the $v\mathcal H_{t-1}$ component of the amplitude $\alpha$.
The first query after a reset forces these moments to vanish when $R$ meets its address support.
The second constrains the images of the first-query address components under the intervening isometry, even across another reset.
For two distinct first-query addresses, the inner products of the projected images sum to zero over all second-query addresses by orthogonality.
A nonzero lower component would leave just two first-query addresses and exclude cancellation elsewhere, forcing a positive sum for this pair.
Since acceptance cannot occur early, a common boundary at $t$ would require a reset on every accepting path.
These records would have total mass one, entirely at harmonic degree $t$.
Lemma~\ref{lem:mass} at this boundary and at the root would give incompatible type~II masses for the same descendants, since $\rho_2(m-t)<\rho_2(m)$ by \eqgoto{1}.
\end{proof}

A reset of mass $w$ leaving $R\ge2$ queries thus contributes $wA_R$ to the type~I mass before the final query.
For $R=1$, the final query's address support still bounds the lower component.
The next lemma covers both choices at the last gap. For $m\ge3$, $(1,m-1)$ has an earlier reset but keeps the last two queries together.

\Needspace{6\baselineskip}
\phantomsection\label{sec:last}
\begin{lemma}\label{lem:last}
In an exact $m$-query algorithm for $F_m$, let $w$ be the accepting mass of any set of records at a segment boundary immediately before the last query.
Their type~II mass satisfies $b\le 2w/3$.
Among exact $m$-query algorithms for $F_m$ with adaptive lengths, the minimum probability that the last two queries belong to the same segment, averaged over $\mathcal A$, is $(3\rho_2(m)-2)_+$, where $x_+=\max(x,0)$.
\end{lemma}
\begin{proof}
For a refined boundary record of positive mass, Appendix~\ref{app:last} represents its amplitude on $\mathcal A$ by a homogeneous degree-$(m-1)$ character sum $G$ supported on $|v|\le2$.
For each input address $i$ used by the last query, the reverse degree bound and \eqgoto{18} exclude degree $m-2$ in $z_iG$. Thus $G$ omits every used address, hence at least two signs.
By \eqgoto{18} the lower component's share $\ell$ of the squared norm is the same on the cube and on $\mathcal A$.
For $S=\sum_i z_i$, the two components give
$\mathbb E_{\mathrm{unif}}|SG|^2/\mathbb E_{\mathrm{unif}}|G|^2=2(1-\ell)+10\ell=2+8\ell$ (Appendix~\ref{app:last}).
Remove two omitted signs from $S$, leaving $S'$. On the support of $G$, $|S|\le4$ for all choices of those signs, so $|S'|\le2$.
Averaging $S^2$ over them gives $(S')^2+2\le6$. Thus $2+8\ell\le6$.
With one query left, $\ell=3b/(4w)\le1/2$ for the record. Summing gives $b\le2w/3$ for the group.
Let $p=\Pr_{\mathcal A}(\text{no boundary at the last gap})$, regardless of earlier resets.
The type~II mass is at most $2(1-p)/3$ on records with a boundary there and at most $p$ on the rest.
By Lemma~\ref{lem:mass}, $\rho_2(m)\le2(1-p)/3+p$, so $p\ge(3\rho_2(m)-2)_+$.

To attain the bound, allow a reset only at the last gap.
We seek mixtures of reset outcomes with type~II fractions ranging from $0$ to $2/3$.
For $\rho_2(m)>2/3$, equality requires fractions $2/3$ on the reset group and $1$ on the coherent group.
Before the decision, three families of amplitudes share a product of $m-2$ disjoint pair differences.
Up to scale and relabeling, the factors on the four remaining signs $z=(z_1,\ldots,z_4)^{\mathsf T}$ are
\begin{equation}\label{eq:19}
               z_1-z_2,\qquad z_1+z_2,\qquad (\mathbf J_4-I_4)z .
\end{equation}
Here $\mathbf J_4$ is the $4\times4$ all-ones matrix.
The $m-2$ unequal pairs contribute $m-2$ ones, so we need odd parity on the last four bits.
A nonzero difference or sum certifies that bits 1 and 2 differ or agree, respectively. After a reset, a fresh XOR on bits 3 and 4 completes the test.
In the third family, one query sends $(\mathbf J_4-I_4)z$ to $\sum_{i<k}z_i z_k(e_i+e_k)$.
The reflection $\mathbf J_4/2-I_4$ sends $e_i+e_k$ to the sum of the two complementary basis vectors.
Complementary products differ by the factor $\prod_{i=1}^4z_i$, so the post-query vector has this eigenvalue.
Measure the eigenspaces and accept for eigenvalue $-1$.

Project each coefficient vector $c$ in \eqgoto{19} onto $(1,1,1,1)$.
On the support of the preceding differences, the projected linear form is a multiple of $v$ and the remainder is a linear combination of sign differences.
By \eqgoto{18} the lower component's share is $|\sum_i c_i|^2/(4\sum_i|c_i|^2)$, summing numerator and denominator over rows in the third family.
Multiplying $0,1/2,3/4$ by $4/3$ gives type~II fractions $0,2/3,1$.
For $\rho_2(m)\le2/3$, use the first two families with masses $1-3\rho_2(m)/2,3\rho_2(m)/2$.
Otherwise use the last two with masses $1-p,p$ for $p=3\rho_2(m)-2$.
Resetting on the first two families leaves only the third coherent, with mass $(3\rho_2(m)-2)_+$.
With $w=1$ and $b_{m+1}=0$, \eqgoto{7} gives $0\le b_N\le b_2=\rho_2(m)<1$.
Section~\ref{sub:construction} uses $m-1$ queries to reach these masses and the \hyperref[app:maps]{isometries in Appendix~\ref*{app:last}} to realize the mixture on the whole cube.
\end{proof}

\Needspace{5\baselineskip}
\phantomsection\label{sub:distributionproof}
\begin{proof}[Necessity in Theorem~\ref{th:history}]
Fix a positive-probability prefix $\pi$ leaving $N\ge2$ queries. For the empty prefix let $h$ be the root.
Otherwise take a refined record $h$ just before the next query, counting it once even after several resets in the gap.
Only input-independent operations intervene after the first reset in this gap, so the state for $h$ is still a scalar times a fixed vector.
Write $w=\Pr_{\mathcal A}(h)>0$ and $f_R(h)=\Pr_{\mathcal A}(\text{next length}=N-R\mid h)$ for $0\le R<N$. Keep the labels orthogonal.
The entry degree is $m-N$ by Lemma~\ref{lem:early} or trivially at the root. Starting at index $N+1$, Lemma~\ref{lem:mass} gives the descendants type~I mass $wA_N$ before the final query.

Group these descendants by the next segment length $N-R$.
Each split group has mass $wf_R(h)$ and is identifiable at its boundary. Later splits do not affect membership.
For $R\ge2$ the group has harmonic degree $m-R$ there, hence type~I mass $wf_R(h)A_R$ before the last query by Lemmas~\ref{lem:early} and~\ref{lem:mass}.
For $R=1$, Lemma~\ref{lem:last} bounds its type~II mass by $2wf_1(h)/3$, leaving at least $wf_1(h)/3$ in type~I.
For $R=0$ we use nonnegativity. After the decision at the last gap the groups are orthogonal.
Adding their type~I contributions and dividing by $w$ gives $\sum_{R=2}^{N-1} A_R f_R(h)+f_1(h)/3\le A_N$.
The records $h$ partition the event $\pi$, so averaging with weights $\Pr_{\mathcal A}(h)/\Pr_{\mathcal A}(\pi)$ replaces $f_R(h)$ by $f_R$ and gives the first inequality of \eqgoto{23}.
The input given $\pi$ need not be uniform. The second inequality follows from $f_0\ge0$.
\end{proof}

\Needspace{5\baselineskip}
\subsection{Realizing every feasible distribution}\label{sub:construction}
To realize the prescribed split probabilities on $\mathcal A$, we keep pair labels coherent until an early reset, when we measure the labels and delete the unequal pairs.
Let $g_0=1$. Index $g_j$ by sequences of $j$ disjoint ordered pairs of distinct input addresses.
For $0\le j<m$, put $M=m-j$, so $2M$ bits remain.
Appending $(a,b)$ to a sequence multiplies its coordinate by $(z_a-z_b)/(\sqrt2\,2M)$ to form $g_{j+1}$.
For a nonzero coordinate, $M+v$ positive and $M-v$ negative signs remain.
Each of the $2(M^2-v^2)$ ordered unequal pairs contributes $4/(8M^2)$ times the coordinate's squared modulus.
Put $\mu=v/M$. For fixed input and scalar coefficients $P,Q$, the norm identity and query action are
\begin{equation}\label{eq:20}
 \begin{aligned}
        \|g_{j+1}\|^2&=(1-\mu^2)\|g_j\|^2,\\
 P g_j\oplus Q g_{j+1}
          &\longmapsto (\mu P-(1-\mu^2)Q)g_j
                         \ \oplus\ (-P-\mu Q)g_{j+1}.            \end{aligned}
\end{equation}

\Needspace{4\baselineskip}
For each pair sequence, the \hyperref[app:maps]{encoding in Appendix~\ref*{app:last}} sends its coordinate to the uniform address direction. The vector of one-pair extensions lies in the image of the difference map, whose inverse sends it to the orthogonal complement.
On $\mathcal A$, $g_t$ has squared norm $H_t=\prod_{k=m-t+1}^m(1-k^{-2})$.
After $0\le t<m$ queries set $N=m-t+1$ as in Lemma~\ref{lem:mass}.
Table~\ref{tab:transition} realizes the two input types of Section~\ref{sub:harmonics}. Orthogonal labels let both rows share one query in superposition.
Row~I supplies pair labels for early resets and row~II produces a rejection flag that vanishes on $\mathcal A$.

\begin{table}[!htbp]
\caption{Oracle action after $t$ queries. With $N=m-t+1$, there are $N-1$ queries left, including this one. Each row has a common input and output scale. Row~II requires $t\ge1$.}\label{tab:transition}
\begin{tabular*}{\linewidth}{@{\extracolsep{\fill}}lcc@{}}
\toprule
Type & Input & Output\\
\midrule
I & $g_t$ & $v g_t/(N-1)\oplus(-g_{t+1})$\\
II & $(1-N^{-2})v g_{t-1}\oplus g_t/N$ & $(v^2-1)g_{t-1}/N\oplus(-v g_t)$\\
\bottomrule
\end{tabular*}
\end{table}

In \eqgoto{20}, $(j,M)=(t,N-1)$ for row~I and $(t-1,N)$ for row~II.
Row~I encodes each coordinate of $g_t$ uniformly over unused addresses.
For a coordinate $h$ of $g_{t-1}$, the unscaled row~II input at unused address $i$ is $h(v-z_i/N)/\sqrt{2N}$, as in Section~\ref{sub:harmonics}.
Each unscaled input row has mass $H_t$ since $H_0=1$ and $H_t=(1-N^{-2})H_{t-1}$ for $t\ge1$.
For retained mass $w$ and type~II mass $0\le b_N\le w$, scale rows I and II by $\sqrt{(w-b_N)/H_t}$ and $\sqrt{b_N/H_t}$, respectively.
A binary measurement tests for the rejection flag in the first output component of row~II and preserves coherence in the complementary subspace.
For $t\le m-2$, the continuing outputs and next inputs contain copies $c\otimes P(x)$ of each $P\in\{v g_t,g_{t+1}\}$, with $c$ independent of $x$.
If $b_{N-1}\le w$, \eqgoto{7} matches the masses for each $P$.
Since both polynomials have positive mass, corresponding coefficient vectors have equal norms and fixed rotations of the copy labels work on the whole cube (\hyperref[app:maps]{Appendix~\ref*{app:last}}).
If we use Table~\ref{tab:transition} unchanged for the final query, we accept on the copies of $v g_{m-1}$ and reject all other outputs.
Indeed, $m-1$ unequal pairs imply $|v|\le1$ and $m$ imply $v=0$.

To allow a reset before the last query ($N=2$), factor out the coordinate of $g_{m-2}$ in each block of $m-2$ ordered pairs.
Row~I gives pair differences and unscaled row~II gives $(2v-z_i)/4$, a quarter of the sum of the other three signs in a nonzero block.
These are the first and third families in \eqgoto{19}. The pair-sum family permits a reset with type~II fraction $2/3$.
For retained mass $w>0$, choose family masses $a,c,d\ge0$ with $a+c+d=w$ and $2c/3+d=b_2$.
Per unit accepting mass, with the common coordinate of $g_{m-2}/\sqrt{H_{m-2}}$ factored out, use $(z_i\mp z_j)/\sqrt{12}$ for $i<j$ in the first two families and $(\mathbf J_4-I_4)z/\sqrt{12}$ in the third.
By the mass equations, the old and new maps from the four signs to the amplitudes have equal column Gram matrices. Thus a fixed isometry suffices (\hyperref[app:maps]{Appendix~\ref*{app:last}}).
The first two families allow a reset before the XOR test. The third retains coherence for the reflection test.
Since $c=3(b_2-d)/2$ and $a=w-3b_2/2+d/2$, nonnegativity requires exactly $(3b_2-2w)_+\le d\le b_2$.
The lower endpoint is feasible for $0\le b_2\le w$ and vanishes iff $b_2/w\le2/3$. For $w=1$ and $b_2=\rho_2(m)$ it gives Lemma~\ref{lem:last}'s allocation.

\Needspace{5\baselineskip}
\begin{proof}[Sufficiency in Theorem~\ref{th:history}]
Fix a positive-probability prefix $\pi$ leaving $N\ge2$ queries. We realize its conditional suffix distribution on uniform accepting inputs of $F_N$ by induction on $N$.
We first compute the mass that would remain unsplit just before the last-gap decision.
Each earlier split removes only type~I mass. The retained mass cannot increase, and its type~II mass cannot decrease.
Thus the remaining type~I mass is smallest at the last gap, the only gap for $N=2$.
For $F_N$, $R$ queries remain after $t=N-R$ queries, so Table~\ref{tab:transition} uses index $R+1$.
With unit initial mass and $b_{N+1}=0$, the first query gives $b_N=1/(N^2-1)$ by \eqgoto{7}.
For $R=N-1,\ldots,2$, removing $f_R$ from type~I would leave mass $W_R=1-\sum_{j=R}^{N-1}f_j$ with type~II mass $b_{R+1}$.
Set $b_R=b_{R+1}+W_R/(R^2-1)$ as in \eqgoto{7}.
Removing $f_j$ reduces each increment with $2\le R\le j$ by $f_j/(R^2-1)$.

Summing gives total mass $W_{\mathrm{end}}=1-\sum_{R=2}^{N-1}f_R$ and type~II mass $b_2=\rho_2(N)-\sum_{R=2}^{N-1} f_R\rho_2(R)$ at the last gap.
Since $b_N>0$ and each $W_R\ge0$, we have $b_2>0$.
By \eqgoto{23}, $W_{\mathrm{end}}-b_2=A_N-\sum_{R=2}^{N-1}f_RA_R\ge f_1/3$.
At each earlier gap, $2\le R<N$, we have $W_R\ge W_{\mathrm{end}}\ge b_2\ge b_N>0$.
Hence $b_{R+1}<b_R\le b_2\le W_R$, so we can prepare the next input rows.
Before the split, row~I has mass $C=W_R+f_R-b_{R+1}>f_R\ge0$.
From unit mass at entry, this gap is reached unsplit with probability $W_R+f_R$ on $\mathcal A$.
To achieve conditional probability $f_R/(W_R+f_R)$, transfer a fraction $f_R/C$ of the mass of row~I to a separate copy.
At $t=N-R$ this row contains copies of $g_t$ with $H_t=\prod_{k=N-t+1}^N(1-k^{-2})$.
Rotate their labels to isolate $\sqrt{f_R/H_t}\,g_t$, leaving row~II unchanged on every input.
Test for this copy. On continuation keep both rows coherent and apply Table~\ref{tab:transition} with masses $W_R-b_{R+1},b_{R+1}$.

On the separated copy, measure the pair sequence $\sigma$, reset and delete its $t$ unequal pairs, preserving the answer.
For a fixed input $x$, the joint probability of this split and label $\sigma$, measured from entry into $F_N$, is $(f_R/H_t)|g_t(x)_\sigma|^2$.
It is constant when all these pairs are unequal and zero otherwise.
For uniform accepting inputs, condition on a label $\sigma$ of positive probability. Each accepting residual string has $2^t$ equally weighted extensions, so the residual input is uniform on the accepting set of $F_R$.
For $f_R>0$, consider the prescribed suffix distribution given the length prefix $(\pi,t)$.
Each of its positive-probability prefixes $\tau$ leaving at least two queries inherits \eqgoto{23} from $(\pi,t,\tau)$.
By induction the same algorithm for $F_R$ realizes this distribution for every such $\sigma$ after relabeling.
Identifying pairs is specific to this construction. Lemma~\ref{lem:early} restricts only the harmonic degree on $\mathcal A$.

At the last gap put $W=W_{\mathrm{end}}$ and $b=b_2$.
Choose the smallest third-family mass $d=(3b-2W)_+$. The first two families then have mass $S=W-d=\min\{W,3(W-b)\}$ available for a reset.
Since $W=f_0+f_1$ and $W-b\ge f_1/3$, we have $f_1\le S$.
If $S>0$, split each of the first two families into copies with squared scales $f_1/S$ and $1-f_1/S$.
On the first copies measure the $N-2$ preceding pairs, family and selected pair. Give the orthogonal complement a single outcome.
With measured labels, reset and test the complementary XOR, accepting zero in the difference family and one in the sum family.
On the complementary outcome the second copies coherently control the same tests and decisions.
If $S=0$, then $f_1=0$ and only the third family remains.

Use the reflection test of Lemma~\ref{lem:last} on the third family whenever present.
The coherent tests share one query. Each reset outcome specifies one fresh query.
Resetting accounts for mass $f_1$, leaving $W-f_1=f_0$ in the current segment.
This includes $N=2$, where $W=1$, $b_2=1/3$ and $S=1$.
Stop at the first rejection flag and pad terminated paths as in Section~\ref{sub:defs}.
No accepting input produces such a flag, so the construction realizes the prescribed distribution.
Pair deletion preserves the answer and the final tests are exact on the whole cube.
\end{proof}

The \hyperref[sub:distributionproof]{necessity argument} gives \eqgoto{23} only on average over $\mathcal A$.
To realize a feasible law on each accepting input, uniformly permute $[n]$ and toss one independent fair coin per run.
On heads complement all bits by applying phase $-1$ at each query to all addresses except the dummy.
This preserves $F_m$ and sends each accepting input to a uniform sample from $\mathcal A$.
For any real-valued function $g$ of $L$, $\min_{\mathcal Q}\max_{x\in\mathcal A}\mathbb E_x g(L_{\mathcal Q})=\min_{\mathcal Q}\mathbb E_{\mathcal A}g(L_{\mathcal Q})$.
Multiplying each prefix constraint by its prefix probability gives a closed linear constraint on a finite simplex, vacuous at probability zero.
An algorithm minimizing the average therefore exists.
The maximum dominates the average, and symmetrizing this algorithm gives equality.

\Needspace{8\baselineskip}
\section{Worst-case segment lengths and full measurement}\label{sec:upper}
We determine the query cost of bounding $L$ under both reset rules, starting with full measurement and ending with Ozols's six-bit problem.
One accepting path suffices for a worst-case lower bound. An upper bound must cover all inputs.

\subsection{A fully measured upper bound}\label{sub:measured}
We combine pair deletion with a balance test to compute $F_m$ under full measurement with at most one extra query.\footnote{Full measurement can be optimal. Distinguishing weight zero from $k$ prescribed distinct weights in $[\lceil n/2\rceil,n]$ takes exactly $k$ queries under this promise, and the tests in~\cite[v1, proof of Theorem~3.1]{XuDist} can be measured separately.}

\begin{proposition}\label{prop:one}
For $m\ge2$, $Q^{\mathrm{seg}}_1(F_m)\le m+1$.
\end{proposition}
\begin{proof}
We induct on $m$. Since $F_2$ tests odd parity, two separately measured XORs suffice.
For $m>2$ put $n=2m$ and recall $v=\frac12\sum_i z_i$.
The first measurement identifies an unequal pair or a bit whose flip reduces $F_m$ to testing balance.
The second branch uses the balance test of~\cite[TQC version, Theorem~2]{AIS}. Query the uniform state and map $z/\sqrt n$ to amplitudes $(\sum_i z_i)/n$ and $(z_i-z_j)/n$ for $i<j$.
This is an isometry since $|\sum_i y_i|^2+\sum_{i<j}|y_i-y_j|^2=n\sum_i|y_i|^2$ for all $y\in\mathbb C^n$.
Reject on the sum outcome, impossible at $v=0$. Otherwise delete the measured unequal pair and repeat, accepting the empty input.
Each deletion preserves $v$ and removes two bits, so the test is exact and uses at most $m$ queries.

To design the first measurement for $F_m$, note that flipping bit $i$ changes $v$ to $v-z_i$.
At $|v|=1$ only $z_i=v$ yields balance, so give $i$ amplitude proportional to $z_i+v$.
For $y\in\mathbb C^n$ put $b=\frac12\sum_i y_i$.
Then $\sum_i|y_i+b|^2=\sum_i|y_i|^2+(n+4)|b|^2$.
By the balance identity the pair differences cancel the extra term, giving
\begin{equation}\label{eq:5}
 \sum_i|2(y_i+b)|^2+(n+4)\sum_{i<j}|y_i-y_j|^2=(n+2)^2\sum_i|y_i|^2 .
\end{equation}
By \eqgoto{5}, the coordinates $2(y_i+b)$ and $\sqrt{n+4}(y_i-y_j)$, divided by $n+2$, define an isometry.
Apply it to $z/\sqrt n$ and measure.
On a pair outcome, deleting the unequal bits preserves $v$ and leaves $F_{m-1}$, solvable in at most $m$ further queries by induction.
On outcome $i$, $z_i+v\ne0$, so $|v|=1$ exactly when $v-z_i=0$.
Test balance in at most $m$ more queries, simulating the flip at each query by a phase $-1$ at $i$ without reading $x_i$.
Either branch uses at most $m+1$ queries, retaining only classical labels between queries.
\end{proof}

\Needspace{7\baselineskip}
\subsection{Query complexity with bounded segment lengths}\label{sub:curve}
We determine when $m$ queries suffice under a bound on $L$ and which boundaries all padded paths can share.
We have $Q_E(F_m)=m$, and Proposition~\ref{prop:one} gives $m+1$ as an upper bound even for $q=1$.

\begin{theorem}[The effect of one extra query]\label{th:curve}
Set $d_m=m-1$ for $2\le m\le11$ and $d_m=m$ for $m\ge12$.
Under either reset rule, for every integer $q\ge1$,
\begin{equation}\label{eq:cost}
 Q^{\mathrm{seg}}_q(F_m)=m+\mathbf1_{\{q<d_m\}},\qquad D_{\mathrm{opt}}(F_m)=d_m.
\end{equation}
For $1\le t<m$, an exact $m$-query algorithm for $F_m$ can have a boundary after query $t$ on every padded path if and only if $t=m-1$ and $m\le11$.
\end{theorem}
\begin{proof}
At the empty prefix, $A_R>A_m$ for $2\le R<m$ by \eqgoto{1}.
Thus \eqgoto{23} forces $f_0+f_1>0$. Some accepting path has first segment length at least $m-1$, excluding any earlier common boundary.
A split at the last gap has coefficient $1/3$, and $A_{11}=89/264>1/3>A_{12}=103/312$.
For $m\ge12$ all split coefficients therefore exceed $A_m$.
Hence $f_0>0$, and some accepting path has $L=m$.

For $m\le11$, omit earlier splits. Since $\rho_2(m)=1-A_m\le2/3$, Lemma~\ref{lem:last} gives a construction with zero coefficient for the third family in \eqgoto{19} on the whole cube.
We can fix the first segment length at $m-1$ and reset every continuing path before the final query.
Padding gives the same boundary after early termination.
For $m\ge12$ use a single segment.
Both constructions obey the fixed-length rule and attain $d_m$.
For $q<d_m$ the lower bound on $L$ excludes $m$ queries, and Proposition~\ref{prop:one} attains $m+1$.
\end{proof}

\phantomsection\label{firstcommit}Suppose an exact $m$-query algorithm for $F_m$ prescribes its first length $T_1$ before querying.
Only termination can shorten this segment. Later resets may be adaptive.
For each $t<m$ with $\Pr(T_1=t)>0$, conditioning on $T_1=t$ preserves exactness on every input since $T_1$ is input-independent.
Continuing paths reset at $t$, and padding gives the same boundary for paths ending by $t$.
Thus $t=m-1$ and $m\le11$ by Theorem~\ref{th:curve}.
Accepting paths use all $m$ queries, so their law is a mixture of $(m-1,1)$ and $(m)$ for $m\le11$ and is concentrated on $(m)$ otherwise.
Randomization realizes every such mixture. Choosing $T_1=d_m$ minimizes $\mathbb E_{\mathcal A}L$ at $d_m$.

\Needspace{6\baselineskip}
\subsection{Four questions on six addresses}\label{ex:direct}
\phantomsection\label{proof:six}For $F_3$, we match the lower bound of four MCQs using only the six input addresses, without ancillas or external randomness.
Each MCQ starts afresh, so \eqgoto{cost} gives $Q_{\mathrm{MCQ}}(F_3)\ge Q^{\mathrm{seg}}_1(F_3)=4$ even allowing a dummy address, finite workspace and randomness in the latter model.
Test $p_{12}$ and $p_{34}$ separately, where $p_{ij}=x_i\oplus x_j$.
Query $(\ket{i}+\ket{j})/\sqrt2$, apply the Hadamard transform on these addresses and measure in the computational basis.
The amplitudes $(z_i\pm z_j)/2$ distinguish equality from inequality, as also follows from the one-query criterion~\cite[Theorem~1]{XuOne} with weights $1/2,1/2$.
If either XOR is one, the only possible even weights are two and four. In this case test $p_{56}$ and accept exactly when $p_{12}\oplus p_{34}\oplus p_{56}=0$.

If both XORs vanish, the input is $(a,a,b,b,c,d)$. We need $c=d$ for parity and must exclude both constants.
The Deutsch--Jozsa circuit~\cite[Section~3]{CEMM} on addresses $1,3,5,6$ selects the last XOR.
Besides the usual constant or balanced cases~\cite[arXiv v3, Section~2.1]{XQpoly}, $k=a+b+c+d$ may be odd.
Query these addresses in uniform superposition, apply the normalized Walsh--Hadamard transform and measure.
The uniform row has probability $|(z_1+z_3+z_5+z_6)/4|^2=(1-k/2)^2$.
On the uniform row, test $p_{13}$ and accept iff it is one. On any other row, test $p_{56}$ and accept iff it is zero.
For $k\in\{0,4\}$ the uniform row is certain and $p_{13}=0$, rejecting both constants.
For $k=2$ only other rows occur, and $c=d$ is equivalent to even parity.
For odd $k$ the input is nonconstant and $(a\oplus b)\oplus(c\oplus d)=1$, so either test works.
The tree uses three questions if either initial XOR is one and four otherwise. Thus $Q_{\mathrm{MCQ}}(F_3)=4$.

\Needspace{6\baselineskip}
\section{Means and threshold probabilities for the longest segment}\label{sec:cost}
With $m$ queries, we first minimize $\mathbb E_{\mathcal A}L$, then maximize $\Pr_{\mathcal A}(L\le q)$ separately for each $q$.
Finally, we compare the minimum means on the full cube, where early rejection can shorten a run.

\Needspace{9\baselineskip}
\subsection{Optimal expectation on accepting inputs}\label{sec:schedule}\label{sub:choose}
We show how adaptive resets reduce the minimum mean to logarithmic order. For $m\ge12$, \hyperref[firstcommit]{fixing the first length} forces $L=m$ on every accepting path.

\begin{theorem}\label{th:tail}
For $m\ge2$, the minimum over exact $m$-query algorithms for $F_m$ with adaptive resets satisfies
\begin{equation}\label{eq:3}
 \min\mathbb E_{\mathcal A}L
 =m-A_m\left(\frac1{A_2}+\sum_{j=2}^{m-1}\frac1{A_j}\right)
 =4\ln m+O(1).
\end{equation}
\end{theorem}
\begin{proof}
By Theorem~\ref{th:history} we may optimize over distributions satisfying \eqgoto{23}.
For uniform accepting inputs of $F_N$, we maximize the expected reduction $\mathbb E_{\mathcal A}(N-L)$ from a single segment.
Section~\ref{sub:construction} implements the following first-query strategy on the whole cube.
At $N=2$, two separate XORs give $(1,1)$ and the maximum reduction of one.
\phantomsection\label{firststrategy}For $N\ge3$, the strategy resets after one query with probability $A_N/A_{N-1}$ on $\mathcal A$, the maximum average allowed by $A_{N-1}f_{N-1}\le A_N$ in \eqgoto{23}.
For a fixed input of $F_N$ with half-sum $v$, the selected copy of $g_1$ gives reset probability $(A_N/A_{N-1})(N^2-v^2)/(N^2-1)$ by \eqgoto{20}.
On a reset we delete the identified unequal pair and recurse on $F_{N-1}$.
Otherwise we finish with Table~\ref{tab:transition} in the same segment, stopping at the first rejection flag.
Let $s_N$ be the strategy's expected reduction on uniform accepting inputs. On a split, the first segment has length one, so the nonempty suffix determines $L$.
The reduction is one plus that of the suffix, giving $s_N=(A_N/A_{N-1})(1+s_{N-1})$.
Dividing by $A_N$ and summing from $s_2=1$ yields $B_N:=s_N/A_N=1/A_2+\sum_{j=2}^{N-1}1/A_j$.

We prove optimality by induction on $N$. Let $N\ge3$.
For any feasible distribution, condition on a first segment of length $N-R$ with $R\ge2$ and $f_R>0$.
Every positive-probability prefix $\tau$ of the suffix leaving at least two queries inherits \eqgoto{23} from $(N-R,\tau)$.
By Theorem~\ref{th:history} the suffix distribution is realizable on uniform accepting inputs of $F_R$ even if the original conditional input distribution is nonuniform.
By induction the expected length of the longest suffix segment is at least $R-s_R$.
On each path $L$ is at least the suffix maximum, so the conditional expected reduction is at most $N-R+s_R$.
Since $A_j$ decreases,
\begin{equation}\label{eq:reduction}
 B_N-B_R=\sum_{j=R}^{N-1}\frac1{A_j}\ge\frac{N-R}{A_R},
 \qquad\text{hence}\qquad
 N-R+s_R\le A_R B_N .
\end{equation}
For $R=1$ the reduction is $1\le B_N/3$ since $B_N\ge B_3=3$. For $R=0$ it is zero.
Averaging over $R$ and applying \eqgoto{23} gives $\mathbb E(N-L)\le B_N(\sum_{R=2}^{N-1}A_R f_R+f_1/3)\le B_N A_N=s_N$.
Finally, \eqgoto{1} gives $1/A_j=4-16/j+O(j^{-2})$, so $B_m=4m-16\ln m+O(1)$.
With $A_m=1/4+O(1/m)$ this yields \eqgoto{3}.
\end{proof}

For $N\ge3$, the first measurement in~\cite[arXiv v2, Section~3.3]{AIN} attains the optimal first-query split probability on $\mathcal A$.
It retains a fraction $\gamma_{2N}$ of each unequal pair's squared amplitude in the coherent subspace, so each of the $N^2-1$ unordered unequal pairs is detected with probability $(1-\gamma_{2N})/N^2$.
For weight gap two, the recurrence from $\gamma_2=0$ in~\cite[arXiv v2, Eq.~(3) and proof of Theorem~8]{AIN} gives $\gamma_{2N}=(N-1)(3N+2)/[(N+1)^2(N^2+3N-2)]$ by induction.
The total is $(1-\gamma_{2N})(1-N^{-2})=A_N/A_{N-1}$ by \eqgoto{1}.
At $N=2$ it is $2/3$ since $\gamma_4=1/9$, whereas our two separate XORs always split.
\phantomsection\label{ex:ozols}For $F_3$, the mean-minimizing distributions are precisely the mixtures of the two adaptive rows of Table~\ref{tab:comparison}.
Here $\gamma_6=11/128$, and the first-query strategy gives $(1,1,1)$ with probability $A_3/A_2=13/16$ and $(3)$ otherwise.

\begin{table}[htbp]
\caption{Three exact three-query algorithms for $F_3$. Probabilities and means are for uniform accepting inputs, maxima for all inputs and paths. The sequence $(1,2)$ never occurs here but can occur with positive probability in other algorithms (Section~\ref{sub:principle}).}\label{tab:comparison}
\begin{tabular*}{\linewidth}{@{\extracolsep{\fill}}lccccc@{}}
\toprule
Strategy & $(1,1,1)$ & $(2,1)$ & $(3)$ & Mean $L$ & Max $L$\\
\midrule
Fixed $(2,1)$ & $0$ & $1$ & $0$ & $2$ & $2$\\
First-query strategy & $13/16$ & $0$ & $3/16$ & $11/8$ & $3$\\
Adaptive, $L\le2$ & $5/8$ & $3/8$ & $0$ & $11/8$ & $2$\\
\bottomrule
\end{tabular*}
\end{table}

\Needspace{4\baselineskip}
The last row of Table~\ref{tab:comparison} gives the same mean with $L\le2$.
Split after one query with probability $f_2=5/8$ on $\mathcal A$ and measure the two remaining XORs separately on that branch.
The retained mass is $W=3/8$, and \eqgoto{7} gives $b_2=1/8+W/3=1/4=2W/3$.
On the retained branch, set $d=0$ in Section~\ref{sub:construction}. Then $a=0$ and $c=W$, leaving only the second family in \eqgoto{19} on the whole cube.
Measure its labels, reset and test the complementary XOR. Stopping at the first rejection flag gives $L\le2$ on every input.
For any feasible distribution for $F_3$, $\mathbb E_{\mathcal A}L=2+f_0-\Pr_{\mathcal A}(L=1)$ since $\Pr_{\mathcal A}(L=3)=f_0$.
Using $f_2=\Pr_{\mathcal A}(L=1)+\Pr_{\mathcal A}((1,2))$ and \eqgoto{23} gives $\mathbb E_{\mathcal A}L\ge3-2f_2-f_1\ge11/8$.
Equality holds iff $\Pr_{\mathcal A}((1,2))=0$, $f_1=13/8-2f_2$ and $f_0=f_2-5/8$.
Then $\Pr_{\mathcal A}(L=1)=f_2$. Mixing the two rows realizes every $5/8\le f_2\le13/16$.

\Needspace{7\baselineskip}
\subsection{Threshold probabilities on accepting inputs}\label{sub:uninterrupted}
We ask which probabilities $\Pr_{\mathcal A}(L\le q)$ a single algorithm can maximize simultaneously.
On six bits, maximizing $\Pr_{\mathcal A}(L=1)$ requires $f_2=13/16$, whereas $\Pr_{\mathcal A}(L\le2)=1$ forces $f_0=0$ and hence $f_2\le5/8$.
For $F_N$, let $P_N(q)=\max\Pr_{\mathcal A}(L\le q)$ over feasible distributions.

\begin{theorem}[Optimal threshold probabilities]\label{th:full}
For every integer $1\le q<m$, the maximum over exact $m$-query algorithms for $F_m$ with adaptive resets satisfies
\begin{equation}\label{eq:2}
 \max\Pr_{\mathcal A}(L\le q)=A_m C_q,\qquad
 C_q=\begin{cases}
  A_{q+1}^{-1},&1\le q\le10,\\
  3,&q=11,\\
  A_q^{-1},&q\ge12 .
 \end{cases}
\end{equation}
For each $S\subseteq\{1,\ldots,m-1\}$, these maxima are simultaneously attainable for all $q\in S$ if and only if $S$ contains at most one element of $\{1,\ldots,11\}$.
\end{theorem}

\begin{proof}
At $N=q+1$, $L\le q$ is equivalent to a split. For $q=1$, two separate XORs give $P_2(1)=1=A_2 C_1$.
For $q\ge2$, the minimum split weight in \eqgoto{23} is $c=\min(A_q,1/3)$, attained at the first or last gap.
Splitting only there gives $P_{q+1}(q)=\min\{1,A_{q+1}/c\}=A_{q+1}C_q$ since $A_{11}>1/3>A_{12}$.
For $N>q+1$, let $f_R$ be the first-segment probabilities of a distribution attaining $P_N(q)$.
Only lengths $N-R\le q$ with $f_R>0$ can contribute to $P_N(q)$, so $R\ge N-q\ge2$.
For $R>q$, the suffix inherits \eqgoto{23} as in the proof of Theorem~\ref{th:tail}, so induction bounds the conditional probability by $P_R(q)=A_R C_q$.
For $2\le R\le q$ the bound holds since $A_R C_q\ge1$.
Thus \eqgoto{23} gives $P_N(q)\le C_q\sum_{R=N-q}^{N-1} A_R f_R\le A_N C_q$.
To attain equality, split after one query with probability $A_N/A_{N-1}$ and use an optimal suffix. Otherwise do not split.

Follow the first-query strategy whenever $N>12$. For every $12\le q<m$, $L\le q$ holds exactly when the recursion reaches $N=q$, with probability $A_m/A_q$.
To optimize one additional threshold $p\le11$ with $p<m$, use a $p$-optimal suffix at $r=\min(m,12)$ remaining queries.
This gives $(A_m/A_r)P_r(p)=A_m C_p$ and preserves all thresholds $q\ge12$ since the suffix has total length at most $12$.

Conversely, suppose one distribution attains both maxima for $p<q\le11$.
For $N>p+1$, equality for $p$ excludes $N-R>p$ at a first split, including $R=1$. Such splits use positive weight in \eqgoto{23} but cannot give $L\le p$.
For $N>q+1$, equality for $q$ also excludes $2\le R\le q$ since $A_R C_q>1$.
Every positive-probability first split then leaves $q+1\le R<N$. Its suffix must attain both maxima or the corresponding average would fall short.
Since $P_N(q)>0$, we can follow such splits to $N=q+1$.
A last-gap split must now have positive probability. Otherwise each split has weight at least $A_q>\max\{A_{q+1},1/3\}$ in \eqgoto{23}. This bounds the probability of a split by $A_{q+1}/A_q$, below the optimum of $1$ for $q\le10$ or $3A_{12}$ for $q=11$.
That last-gap split has first length $q>p$, contradicting equality for $p$ since $N=q+1>p+1$.
\end{proof}

\Needspace{8\baselineskip}
An uninterrupted run has no split anywhere, whereas Lemma~\ref{lem:last} concerns only the last gap.
Taking $q=m-1$ in \eqgoto{2} gives $\min\Pr_{\mathcal A}(L=m)=1-A_m C_{m-1}$.
This is zero through $m=11$, $1/104$ at $m=12$, and
$1-A_m/A_{m-1}=4m/[(m+1)(m^2+3m-2)]$ for $m\ge13$.
For $N\ge4$, \eqgoto{reduction} is strict for $2\le R<N-1$ since $A_j$ strictly decreases. For $R=1$, $1<B_N/3$ since $B_N>B_3=3$.
Thus a mean minimizer has $f_R=0$ for $1\le R<N-1$, and equality in the weighted bound in \eqgoto{23} forces $f_{N-1}=A_N/A_{N-1}$.
Equality in the suffix bound requires the conditional suffix to minimize the mean.

For $3\le q<m$, we thus have $L\le q$ iff the first $m-q$ segments have length one.
The conditional probabilities multiply to $A_m/A_q$, below \eqgoto{2} exactly for $3\le q\le11$.
For $m\ge3$ the first-query strategy reaches $N=3$ with probability $A_m/A_3$.
Choosing the first or second adaptive row of Table~\ref{tab:comparison} there gives $P_m(1)$ or $P_m(2)$, respectively, without increasing the mean.
For $m=2$ separate XORs minimize the mean and attain $P_2(1)=1$.
Thus minimizing $\Pr_{\mathcal A}(L=m)$ conflicts with minimizing the mean exactly for $4\le m\le12$.
At $m=12$ the first-query strategy minimizes the mean at about $3.5075$, with $\Pr_{\mathcal A}(L=12)=1-A_{12}/A_{11}=24/1157$.
Minimizing $\Pr_{\mathcal A}(L=12)$ requires all splits on $\mathcal A$ at the last gap, the only one of weight $1/3$. Thus $(11,1)$ and $(12)$ have probabilities $103/104$ and $1/104$ on $\mathcal A$, raising the mean to $11+1/104$.

\Needspace{13\baselineskip}
\subsection{Optimal expectations on the full Boolean cube}\label{sec:cube}\label{sc:uniform}
We now minimize $\mathbb E_{\mathrm{unif}}L$ under both rules, allowing even a prescribed segment to end early on rejection.
We compare record probabilities under the two input distributions just before a segment first exceeds a given threshold. Summing over thresholds lets us optimize the mean without optimizing every threshold.

\begin{proposition}\label{prop:cube}\label{prop:ratio}
For $m\ge2$, the \hyperref[firststrategy]{first-query strategy} implemented as in Section~\ref{sub:construction} minimizes $\mathbb E_{\mathrm{unif}}L$ among exact $m$-query algorithms for $F_m$ with adaptive resets.
The minimum over algorithms that choose the first length before querying and allow adaptive resets thereafter equals the fixed-length minimum.
Allowing early termination, we obtain the following adaptive and fixed-length minima.
\begin{equation}\label{eq:ratio}
 E_m^{\mathrm{ad}}=2m/15+O(1),\qquad E_m^{\mathrm{fix}}=4m/5+O(1),\qquad
 E_m^{\mathrm{ad}}/E_m^{\mathrm{fix}}\longrightarrow 1/6 .
\end{equation}
\end{proposition}
\begin{proof}
Keep $m$ fixed. With $K$ queries left, set
\begin{equation}\label{eq:cube-coefficients}
 \alpha_K=\prod_{i=K+1}^m\frac{1-1/(2i)}{1-1/i^2}\quad(1\le K\le m),
 \qquad \delta_K=\tfrac{K-1}{2}\alpha_{K+1}\quad(1\le K<m).
\end{equation}
After $t=m-K$ queries, $1\le K<m$, let $H$ be an event determined by orthogonal records after boundary decisions and before the next query.
For $w=\Pr_{\mathcal A}(H)$ and type~II mass $b$ of $H$ at index $K+1$ in \eqgoto{7}, we claim
\begin{equation}\label{eq:28}
 \Pr_{\mathrm{unif}}(H)\ge\alpha_K w+\delta_K b .
\end{equation}
On $\mathcal A$, each amplitude has harmonic components $h_t$ and $v h_{t-1}$ by \eqgoto{6}.
On the cube the degree bound $t$ makes the first independent of $v$ and the second of the form $u+v r$, where $u,r\in\mathcal H_{t-1}$.
Injectivity on each accepting layer (Section~\ref{sub:harmonics}) identifies the first with $h_t$ and gives $u\pm r=\pm h_{t-1}$, so $u=0$ and $r=h_{t-1}$.
By layerwise orthogonality, lower harmonic degrees add only nonnegative squared norm. The bound is tight if each selected amplitude lies in $\mathcal H_t+v\mathcal H_{t-1}$ on the cube.

By the layer norm formula \eqgoto{layer-norm}, $\mathbb E_{\mathrm{unif}}|h_t|^2/\mathbb E_{\mathcal A}|h_t|^2$ is constant for $h_t\ne0$. Take a product of disjoint pair differences.
With $2i$ bits left, the next fixed pair differs with probability $1/2$ on the cube and $(i^2-1)/(i(2i-1))$ on the accepting layers.
Conditioning on this pair being unequal leaves each distribution uniform on the remaining inputs of the corresponding type. Multiplying the ratios gives $\alpha_K$.
For $v h_{t-1}$ the ratio is $(K+1)\alpha_{K+1}/2$, since $v^2=1$ on $\mathcal A$ and $v$ has mean square $(K+1)/2$ on the remaining $2(K+1)$ independent signs.
The type~II fraction in Section~\ref{sub:harmonics} gives accepting mass $s=(1-(K+1)^{-2})b$ at harmonic degree $t-1$.
On the cube the two contributions sum to $\alpha_K(w-s)+(K+1)\alpha_{K+1}s/2=\alpha_K w+\delta_K b$.

For the construction in Section~\ref{sub:construction}, fix a continuing record after $t$ queries.
Suppose early resets have deleted $r$ unequal pairs. Up to a constant, the unnormalized amplitude is the product $D$ of their sign differences times the residual amplitude after $t-r$ queries.
For a harmonic polynomial $h_j$ of degree $j$ on the remaining signs, $Dh_j\in\mathcal H_{r+j}$ by disjointness.
The remaining half-sum $v_{\rm rem}$ satisfies $Dv_{\rm rem}=Dv$ since the deleted pairs cancel wherever $D\ne0$.
Thus the unflagged outputs of Table~\ref{tab:transition}, multiplied by $D$, lie in $\mathcal H_t+v\mathcal H_{t-1}$.
Fixed rotations and the last-gap isometry preserve this span.
In particular, on the support of the preceding differences the pair sum in \eqgoto{19} is $z_1+z_2=v+(z_1+z_2-z_3-z_4)/2$ after relabeling.
Stopping at the first rejection flag therefore gives equality in \eqgoto{28} for continuing records.

Fix an integer $1\le q<m$ and put $\mu=\Pr_{\mathcal A}$. Gap $i$ leaves $i$ queries, so smaller indices occur later.
For $1\le i\le m-q$, let $E_i$ mean that some segment reaches length $q+1$ by query $m-i+1$ in the padded sequence.
At gap $i$ we know of any earlier crossing. We also know whether the next query extends a segment of length $q$, since reset and halt decisions are recorded and padding adds only ones.
Thus $E_i$ is known before that query.
With $E_{m-q+1}=\varnothing$, we have $E_{i+1}\subseteq E_i$ and $E_1=\{L>q\}$.
The event $E_1$ may include records that have already halted. A first crossing $E_i\setminus E_{i+1}$ requires a real query, so all its records are still active at gap $i$.

For an event $H$ known at gap $i$, write $\mathcal B_i(H)$ for its type~II mass (index $i+1$).
At a fixed gap this mass is additive on disjoint record events and $0\le\mathcal B_i(H)\le\mu(H)$.
At later gaps $H$ includes all its descendants, so \eqgoto{7} gives $\mathcal B_{i-1}(H)=\mathcal B_i(H)+(A_{i-1}-A_i)\mu(H)$ for $2\le i<m$.
Define $\Phi_i(H)=\alpha_i\mu(H)+\delta_i\mathcal B_i(H)$.
For $2\le i<m$, put $\xi_i=\delta_i-\delta_{i-1}\ge0$ since $\alpha_i$ is nondecreasing.
By \eqgoto{cube-coefficients} and \eqgoto{1}, $\alpha_i-\alpha_{i-1}=\delta_{i-1}(A_{i-1}-A_i)$.
The terms in $\mu(H)$ therefore cancel, leaving $\Phi_i(H)-\Phi_{i-1}(H)=\xi_i\mathcal B_i(H)$.
Apply \eqgoto{28} to the disjoint events $E_i\setminus E_{i+1}$.
By additivity at gap $i$, each lower bound is $\Phi_i(E_i)-\Phi_i(E_{i+1})$.
Pairing terms for the same event at consecutive gaps and using $\delta_1=0$ gives
\begin{equation}\label{eq:29}
 \Pr_{\mathrm{unif}}(L>q)\ge
 \sum_{i=1}^{m-q}[\Phi_i(E_i)-\Phi_i(E_{i+1})]
 =\alpha_1\mu(L>q)+\sum_{i=2}^{m-q}\xi_i \mathcal B_i(E_i).
\end{equation}

For $2\le i\le m-q$, we first bound $\mathcal B_i(E_i^c)$ from above. Put $k=i+q-1$.
On $\mathcal A$, a path outside $E_i$ must have a reset in at least one of the gaps $k,k-1,\ldots,i$.
Otherwise the $q+1$ queries from $m-k$ to $m-i+1$ lie in one segment.
Let $G_R$ be the event that the first reset within this window occurs at gap $R$, $i\le R\le k$.
Membership is known at gap $R$. We keep all descendants, including paths that crossed earlier.
On $\mathcal A$ the groups are disjoint and $E_i^c\subseteq\bigcup_{R=i}^kG_R$, possibly strictly. Hence $\mathcal B_i(E_i^c)\le\sum_{R=i}^k\mathcal B_i(G_R)$.
By Lemmas~\ref{lem:mass} and~\ref{lem:early}, each group has $\mathcal B_i(G_R)=(A_i-A_R)\mu(G_R)$ and type~I mass $A_R\mu(G_R)$ before the final query.
Since $A_R\ge A_k$, we have $A_k\sum_{R=i}^k\mu(G_R)\le\sum_{R=i}^k A_R\mu(G_R)\le A_m$.
Subtracting the upper bound on $\mathcal B_i(E_i^c)$ from the total $A_i-A_m$ in \eqgoto{7} and using $0\le A_i-A_R\le A_i-A_k$ gives
\begin{equation}\label{eq:cube-saving}
 \mathcal B_i(E_i)\ge A_i-A_m-\sum_{R=i}^k(A_i-A_R)\mu(G_R)
 \ge A_i(1-A_m/A_k).
\end{equation}

On accepting paths of the first-query strategy, all segments before the last have length one.
If the final segment starts by query $m-k$, it reaches length $q+1$ by query $m-i+1$.
Otherwise the first $m-k$ queries all end in resets, leaving only $q$ more queries by that time.
Thus on $\mathcal A$, $E_i^c=G_k$ and all other groups are empty.
The successive reset probabilities multiply to $\mu(G_k)=A_m/A_k$, giving equality in \eqgoto{cube-saving}.
Stopping at the first rejection flag also makes \eqgoto{28} tight on each first-crossing event, giving equality in \eqgoto{29}.

\Needspace{4\baselineskip}
Write $L_*$ for the longest segment length in this implementation and $L$ for that in any exact adaptive $m$-query algorithm for $F_m$.
Since $\xi_i\ge0$, we may insert \eqgoto{cube-saving} into \eqgoto{29}. Only $\alpha_1\mu(L>q)$ in the resulting lower bound depends on the algorithm.
Subtract the equality for $L_*$ and sum over $q$, using $\mathbb E L=1+\sum_{q=1}^{m-1}\Pr(L>q)$ under either distribution.
\begin{equation}\label{eq:mean-comparison}
 \mathbb E_{\mathrm{unif}}L-\mathbb E_{\mathrm{unif}}L_*
 \ge \alpha_1\bigl(\mathbb E_{\mathcal A}L-\mathbb E_{\mathcal A}L_*\bigr).
\end{equation}
By Theorem~\ref{th:tail} the right side is nonnegative. Thus the strategy minimizes both means.

To evaluate its mean on the cube, put $r_k=\Pr_{\mathcal A}(L_*>k)=1-A_m/A_{\max(2,k)}$ for $1\le k<m$.
The index $2$ accounts for the two separate XORs at $F_2$.
Equality in \eqgoto{cube-saving} gives $\mathcal B_i(E_i)=A_i r_{i+q-1}$.
Sum \eqgoto{29} at equality, grouping by $k=i+q-1$ with $2\le i\le k$ in the second sum.
The coefficient of $r_k$ is $\alpha_1+\sum_{i=2}^k A_i\xi_i=\alpha_k+\delta_k A_k$, since $(\alpha_i+\delta_i A_i)-(\alpha_{i-1}+\delta_{i-1}A_{i-1})=A_i\xi_i$.

For the fixed-length minimum, put $U_{m,K}=\alpha_K+\delta_K(A_K-A_m)$ for $1\le K<m$.
Even with adaptive later resets, \hyperref[firstcommit]{conditioning on each prescribed first length} gives $T_1\ge d_m$ almost surely.
For $1\le q<d_m$, the event $H$ that the first segment actually exceeds $q$ queries is known at gap $K=m-q$.
It contains every accepting path, so $\mathcal B_K(H^c)\le\mu(H^c)=0$ and $\mathcal B_K(H)=A_K-A_m$ by \eqgoto{7}.
Thus \eqgoto{28} gives $\Pr_{\mathrm{unif}}(L>q)\ge\Pr_{\mathrm{unif}}(H)\ge U_{m,K}$.
Use Section~\ref{sub:construction} with first length $d_m$, stopping at the first rejection flag and resetting after $d_m$ queries if the run continues.
At most one query follows, so $L$ equals the actual first length.
Hence \eqgoto{28} is tight for $H$ when $q<d_m$, and the tail vanishes for $q\ge d_m$.

Write $T_m=\sum_{K=1}^{m-1}U_{m,K}$ and $Z_m=\sum_{K=1}^{m-1}\alpha_K/A_{\max(2,K)}$.
The fixed-length sum omits $U_{m,1}=\alpha_1$ for $m\le11$.
For $K\ge2$, substituting $r_K$ gives $(\alpha_K+\delta_K A_K)r_K=U_{m,K}-A_m\alpha_K/A_K$. At $K=1$ the subtracted term is $A_m\alpha_1/A_2$ since $\delta_1=0$. Summing gives
\begin{equation}\label{eq:fixed-means}
\begin{aligned}
 E_m^{\mathrm{ad}}  &=1+T_m-A_m Z_m,\\
 E_m^{\mathrm{fix}} &=1+T_m-\mathbf1_{\{m\le11\}}\alpha_1 .
\end{aligned}
\end{equation}
Expanding the product in \eqgoto{cube-coefficients} gives $\ln\alpha_K=-\sum_{i=K+1}^m1/(2i)+O(1/K)$, so $\alpha_K=\sqrt{K/m}(1+O(1/K))$ uniformly in $K$.
Using $\delta_K=(K/2+O(1))\alpha_K$ and $A_K=1/4+1/K+O(K^{-2})$ gives
\begin{equation}\label{eq:cube-terms}
 U_{m,K}=\sqrt{K/m}\big(3/2-K/(2m)+O(1/K)\big),\qquad
 \frac{A_m\alpha_K}{A_{\max(2,K)}}=\sqrt{K/m}\big(1+O(1/K)\big).
\end{equation}
In \eqgoto{cube-terms} the errors are $O(1/\sqrt{mK})$ per term and sum to $O(1)$. For $p=1/2,3/2$, integral comparison gives $\sum_{K=1}^{m-1}(K/m)^p=m/(p+1)+O(1)$.
Hence $T_m=4m/5+O(1)$ and $A_m Z_m=2m/3+O(1)$. Substituting in \eqgoto{fixed-means} proves \eqgoto{ratio}.
\end{proof}

\Needspace{7\baselineskip}
\section{Conclusions and open problems}\label{sec:conclusions}
We compare the effects of resets on query counts and segment lengths, then ask how far the results for $F_m$ extend.
For $m\ge3$, full measurement raises the minimum query count for $F_m$ from $m$ to $m+1$.
At the optimal count $m$, both rules give the same minimum worst-case $L$. In this range only adaptive resets allow a one-query first segment with positive probability on $\mathcal A$.
For $m=2$ both rules allow every mixture of $(1,1)$ and $(2)$.
For $m\ge12$, adaptive resets lower the minimum mean of $L$ on $\mathcal A$ from $m$ to $4\ln m+O(1)$.
Under the adaptive rule, the first-query strategy that stops at the first rejection flag minimizes the mean on both $\mathcal A$ and the full cube.
On the cube the minima under both rules grow linearly, and the ratio of the adaptive to the fixed-length minimum tends to $1/6$.

We ask whether adaptive resets can strictly reduce the minimum worst-case value of $L$ for some Boolean function $f$ when both rules allow at most $Q_E(f)$ queries.
For $f=\operatorname{EXACT}^n_{k,\ell}$ with $0\le k<\ell\le n$, a second problem is to determine when $Q^{\mathrm{seg}}_1(f)>Q_E(f)$ with a dummy address and arbitrary finite workspace.

\Needspace{14\baselineskip}
\par\addvspace{13pt}
\pdfbookmark[1]{Statements and Declarations}{declarations}
{\noindent\Large\bfseries Statements and Declarations\par}
\nobreak\vspace{4pt}
\begingroup
\small
\setlength{\parskip}{2pt}
\noindent Funding. The National Natural Science Foundation of China provided partial support through grants 62272208 and 62572221.

\noindent Competing interests. The authors have no competing interests to declare.

\noindent Author contributions. G.X. conceived and supervised the study, secured funding and performed the formal analysis. G.X. and H.R. developed the methods. G.X., H.R. and Z.L. conducted the research and wrote the first draft. G.X., H.R., Z.L. and Y.Z. prepared the visualizations. H.R., Z.L., Y.Z. and J.Z. validated the results. All authors reviewed and edited the manuscript.

\noindent Data and code availability. All calculations are self-contained. No external data or code are needed.

\noindent Use of generative AI. We used OpenAI's ChatGPT for literature searches, derivations, proof checks and writing. The authors are responsible for the results and the final manuscript.
\par
\endgroup

\appendix
% Number appendix equations separately and give them distinct PDF destinations.
\counterwithin*{equation}{section}
\renewcommand*{\theequation}{\Alph{section}\arabic{equation}}
\renewcommand*{\theHequation}{app.\Alph{section}.\arabic{equation}}

\Needspace{4\baselineskip}

\section{Layer norms and query transitions}\label{app:norm}\label{app:harm}
We derive the harmonic decomposition and layer norms, then prove the query transitions in Section~\ref{sub:harmonics}.
To prove \eqgoto{6}, take $d$ signs with half-sum $s$.
The permutation average of a degree-$a$ character is $\binom da^{-1}\sum_{r=0}^a(-1)^r\binom{d/2-s}{r}\binom{d/2+s}{a-r}$, of degree at most $a$ in $s$.
Subtract the average and telescope each difference along a decomposition into transpositions.
For $\chi_T$, swapping $i\in T$ with $k\notin T$ gives the difference $(z_i-z_k)\chi_{T\setminus\{i\}}$.
Where this is nonzero the other signs still have half-sum $s$.
Induction on $a$ now gives terms $h_j p(s)$ with $h_j\in\mathcal H_j$ on the $d$ signs and $j+\deg p\le a$.
For $d=n$ we have $s=v$ and $v^2=1$ on $\mathcal A$, so only the constant and linear terms in $v$ are needed.
Distinct harmonic degrees are orthogonal on each layer. A lower-degree monomial misses a pair in a higher-degree product, so swapping that pair gives cancellation.
Global complementation preserves uniform measure on $\mathcal A$ and negates $v$, so $\mathcal H_j$ and $v\mathcal H_j$ have opposite parity and are orthogonal.
For $1\le t<m$, both terms for $j\le t-2$ already lie in $\mathcal P_{t-1}$, as does $\mathcal H_{t-1}$.
Thus $j+\deg p\le t$ leaves precisely $\mathcal H_t$ and $v\mathcal H_{t-1}$ in the orthogonal complement, proving \eqgoto{6}.
For $t=0$ only constants occur.

We prove \eqgoto{layer-norm} for any $n$, even or odd, by comparing layer and coefficient inner products.
For $h=\sum_{|T|=j}c_T\chi_T\in\mathcal H_j$ and $|R|<j$, we have $\sum_{T\supset R}c_T=0$. In each product of differences, $R$ misses a pair whose two choices cancel.
For $j$-sets $S,T$, expand the layer inner product of $\chi_S,\chi_T$ as a function of $a=|S\cap T|$ in the basis $\binom ak$.
For harmonic coefficient vectors $c,d$, summing the $k$th basis function against $\overline{c_S}d_T$ gives $\sum_{|R|=k}\overline{\sum_{S\supseteq R}c_S}\sum_{T\supseteq R}d_T$.
Only $k=j$ survives, when this sum is the coefficient inner product.
To find the factor, take a product of $j$ disjoint differences.
Its squared coefficient norm is $2^j$. On the weight-$w$ layer its square is $4^j$ at $2^j\binom{n-2j}{w-j}$ inputs and zero elsewhere.
Dividing the layer average by $2^j$ gives the factor in \eqgoto{layer-norm}, positive exactly when $j\le\min(w,n-w)$.

\Needspace{4\baselineskip}
To see how a query changes harmonic degree, fix an address $i\in[n]$ after $0\le t<m$ queries.
The query multiplies this component by $z_i$. To isolate $z_i$, apply the permutation argument to the other $2m-1$ signs with half-sum $s=v-z_i/2$.
Choose a degree-$j$ harmonic basis on these signs, orthogonal in coefficient space.
At $i$ each basis element $h$ contributes $h[A(s)+z_iB(s)]$, with $\deg A\le t-j$, $\deg B\le t-j-1$.
Substitution and $z_i^2=1$ give $h[C(v)+z_iD(v)]$ with the same respective bounds.
Put $M=m-j$ and $\mu=v/M$.
Write the contribution as $h[P(v)+(\mu-z_i)Q(v)]$, where $P=C+\mu D$ and $Q=-D$ retain the respective bounds. A negative bound forces zero.
The two terms, when nonzero, have global harmonic degrees $j,j+1$, respectively.
Indeed, wherever a product $h$ of $j$ disjoint differences is nonzero, $\mu-z_i=(2M)^{-1}\sum_k(z_k-z_i)$ over the $2M$ unpaired addresses including $i$.
Each nonzero summand adds a disjoint difference.

At fixed $v,z_i$ the layer inner product on the other signs preserves orthogonality of the basis elements.
At fixed $v$, the mean of $z_i$ weighted by $|h|^2$ is $\mu$ whenever the layer average of $|h|^2$ is positive.
For a product this follows by symmetry after deleting $j$ unequal pairs.
For any harmonic $h$ of degree $j$, the squared coefficient norm factors out at each $z_i$ by the layer norm formula and cancels in the mean.
Thus $\mu-z_i$ has weighted mean zero and second moment $1-\mu^2$, giving orthogonality and the relative squared norms.
On $\mathcal A$, $v^2=1$.
By \eqgoto{6}, the four terms $h,vh,(\mu-z_i)h,v(\mu-z_i)h$, when nonzero and allowed by the degree bounds, lie respectively in $\mathcal E_j,\mathcal E_{j+1},\mathcal E_{j+1},\mathcal E_{j+2}$.
Since the input lies in $\mathcal E_t$, only $j\in\{t,t-1,t-2\}$ with $j\ge0$ can contribute.
The reverse degree bound requires the output to be orthogonal to $\mathcal P_t$.
Multiplication by $z_i$ preserves orthogonality between distinct basis elements at fixed $v,z_i$.
Every test polynomial in $\mathcal P_t$ admits the same decomposition, with each block still in $\mathcal P_t$.
We can therefore test each output block separately.
\begin{enumerate}
\item Type I. For $j=t$ the input is a multiple of $h$. Since $z_i h=\mu h-(\mu-z_i)h$ and $\mu^2=1/M^2$ on $\mathcal A$, a fraction $1/M^2$ of the mass stays at harmonic degree $t$ and the rest moves up one degree.
\item Type II. For $j=t-1$ the input is $h(av+b(\mu-z_i))$ with $M\ge2$.
Since $z_i(\mu-z_i)=-(1-\mu^2)-\mu(\mu-z_i)$, the weighted mean shows that the output is orthogonal to $h$ precisely when $a/M=b(1-1/M^2)$.
For a nonzero input, $b/a=M/(M^2-1)$, so the fraction of mass in the lower component $vh$ is
$\bigl(1+(1-M^{-2})|b/a|^2\bigr)^{-1}=1-M^{-2}$.
On $\mathcal A$ the input is proportional to $h(v-z_i/M)$.
For this representative the identity $z_i(v-z_i/M)=(v^2-1)/M-v(\mu-z_i)$ holds on the cube.
Only harmonic degree $t$ survives on $\mathcal A$.
\item Excluded case. For $j=t-2$ only $chv(\mu-z_i)$ is possible. On $\mathcal A$ the output projects onto $\operatorname{span}\{hv\}$ as $-c(1-M^{-2})hv$. This must vanish by the reverse degree bound, so $c=0$ since $M\ge3$.
\end{enumerate}
For $t=m-1$ and $j=t$, $M=1$ and $\mu=z_i$ wherever $h\ne0$ on $\mathcal A$.
All type~I mass then stays at degree $t$.
We do not apply \eqgoto{6} after the last query.

\Needspace{5\baselineskip}
\section{The early reset lemma}\label{app:early}
We prove the single-record assertion of Lemma~\ref{lem:early} by using the next two queries to rule out the lower harmonic component on $\mathcal A$.
Fix a refined record at a boundary after query $t$, $1\le t\le m-2$.
As early acceptance is impossible, records at formal boundaries vanish on $\mathcal A$. We may therefore assume an actual reset.
Write $\alpha$ for the unnormalized scalar amplitude and $\mathbb E$ for the uniform average over $\mathcal A$.
Here $w$ denotes an array of complex moments of $\alpha$, with the Euclidean norm.

\begin{proof}
The first query after the reset restricts the support of $w$.
Together the two queries force exactly two first-query addresses if $w\ne0$. Excluding cancellation elsewhere will then contradict orthogonality of their images.
Both constraints follow from the reverse degree bound in Section~\ref{sub:harmonics}.
After query $r$, each coordinate multiplied by $\mathbf1_{\mathcal A}$ has minimum Fourier degree at least $r$.
Fixed operations and projection onto a record preserve this bound.
The second query involves two moment orders since multiplying a degree-$(t+1)$ character by $z_i$ with $i\in[n]$ gives degree $t$ or $t+2$.

Put $j=t-1$ and $n'=n-2j\ge6$. Write $W_T=\mathbb E\alpha\chi_T$ for $|T|=t$ and $Q_F=\mathbb E\alpha\chi_F$ for $|F|=t+2$. For each $j$-set $R$, let $w_R=\sum_{T\supset R}W_T$.
In $2v\chi_R$, the terms from addresses in $R$ have degree $t-2$ and are orthogonal to $\alpha$.
Thus $w_R=2\mathbb E\alpha v\chi_R$.
By Section~\ref{sub:harmonics}, $\alpha|_{\mathcal A}\in\mathcal E_t$.
If $\alpha|_{\mathcal A}$ lies in $\mathcal H_t$, every $w_R$ vanishes since $v\chi_R$ has harmonic degree at most $j=t-1$.
Conversely, $w=0$ makes $\alpha$ orthogonal to $v\mathcal H_j$, since products of $j$ differences expand in the $\chi_R$.
By \eqgoto{6} only $\mathcal H_t$ remains.
To sum the second-query constraints we will use
\begin{equation}\label{eq:8}
 \sum_{R\supset C} w_R=0\quad (|C|=j-1).
\end{equation}
This is vacuous for $j=0$. Otherwise substitute $\sum_{a\notin C}z_a=2v-\sum_{a\in C}z_a$ and use $v^2=1$ and orthogonality to lower degrees.

Suppose, for a contradiction, that $w\ne0$.
The record enters the first query after the reset in the state $\alpha(x)\ket{\psi}$ for a fixed unit vector $\ket{\psi}$.
Let $I\subseteq[n]$ be the set of input addresses in its support, $a=|I|$ and $B=[n]\setminus I$.
After $b$ further queries, each unnormalized coordinate still includes the factor $\alpha$ and has minimum Fourier degree at least $t+b$ when multiplied by $\mathbf1_{\mathcal A}$.
At $b=1$ a dummy component would leave $\alpha$ unchanged.
Since $\deg\alpha\le t$, the bound would make $\alpha$ orthogonal to itself on $\mathcal A$, contrary to $w\ne0$.
For $i\in I\cap T$, some post-query coordinate is a nonzero constant times $z_i\alpha$.
Testing it against $\chi_{T\setminus\{i\}}$ gives $0=\mathbb E[z_i\alpha\chi_{T\setminus\{i\}}]=W_T$.
Thus $W_T$ vanishes whenever $T$ meets $I$, and the definition of $w_R$ gives the same support restriction for $w$.
The single-address argument of Section~\ref{sub:harmonics} gives $a\ge2$.

To apply the bound at $b=2$, let $v_i$ be the orthogonal components of the fixed unit vector at $i\in I$.
The intervening isometry $V$ records outcomes orthogonally and stores discarded systems in an inaccessible environment, even across resets.
For second-query address projections $P_l$, put $p_i(l)=P_lVv_i$ and form the auxiliary sum $q(l)=\sum_{i\in I}p_i(l)$ without oracle signs.
The same $V$ serves all $l$, including the dummy, so
\begin{equation}\label{eq:orth}
  \sum_l\langle p_i(l),p_k(l)\rangle=\langle Vv_i,Vv_k\rangle=0\qquad(i\ne k).
\end{equation}
Even when $q(l)=0$, the individual projections $p_i(l)$ in \eqgoto{orth} may be nonzero.
Fix $l$ and write $p_i=p_i(l)$, $q=q(l)$.
After the second query the entire unnormalized component at $l$ is $z_l\alpha\sum_{i\in I}z_i p_i$.
For $l\ne0$, test this component against $\chi_{U\setminus\{l\}}$ for each $(t+1)$-set $U$ containing $l$, so $z_l\chi_{U\setminus\{l\}}=\chi_U$.
For $l=0$, use $z_0=1$ and test against $\chi_U$ for every $(t+1)$-set $U$.
Both tests have degree below $t+2$. In $z_i\chi_U$ the index $i$ is removed if present and added otherwise.
Write $D+i=D\cup\{i\}$ for $i\notin D$. The bound for $b=2$ gives
\begin{equation}\label{eq:11}
 \sum_{i\in I\cap U} W_{U\setminus\{i\}}p_i+
 \sum_{i\in I\setminus U}Q_{U+i}p_i=0 .
\end{equation}

To use the support restriction on $W,w$ in \eqgoto{11}, we eliminate $Q$ by finding $\nu,g$ such that
\begin{equation}\label{eq:9}
 Q_F=-\nu\sum_{\substack{T\subset F\\|T|=t}} W_T
     -g\sum_{\substack{R\subset F\\|R|=j}}w_R .
\end{equation}
By linearity and \eqgoto{6}, it suffices to verify \eqgoto{9} for products of $t$ disjoint differences and for $v$ times products of $j$ disjoint differences.
Write either generator as $KA$, where $K$ is a product of $j=t-1$ disjoint differences.
Where $K\ne0$ the paired signs cancel, so $A=\sum_i b_i z_i$ is another difference or half the sum of the $n'$ unpaired signs.

If $F$ contains both or neither member of a pair in $K$, swapping the pair fixes $F$ and negates the generator.
The swap reindexes each sum in \eqgoto{9} and negates it, so both sums and $Q_F$ vanish.
Otherwise $F$ selects one member of each pair in $K$, leaving a set $D$ of $t+2-j=3$ unpaired indices.
Condition on unequal signs in the $j$ pairs of $K$ and divide out the event probability times $2^j(-1)^d$, where $d$ counts selected second members.
Let $\mathbb E'$ average uniformly over the remaining signs summing to $\pm2$.
Put $W'_i=\mathbb E'[Az_i]$ and $Q'_D=\mathbb E'[A\chi_D]$.
By antisymmetry, a contributing $T$ consists of the selected pair members and one index in $D$.
The same swaps applied to $w_R=2\mathbb E[\alpha v\chi_R]$ leave only the set $R$ of selected pair members in the second sum.
Extending $R$ by a paired index gives zero by antisymmetry. Thus $w_R$ sums over all $n'$ unpaired indices, including those outside $D$.
Hence \eqgoto{9} reduces to $Q'_D=-\nu\sum_{i\in D}W'_i-g\sum_iW'_i$.

To determine $\nu,g$, write $\rho,\eta$ for the means of products of two and four distinct remaining signs.
Averaging $(\sum_i z_i)^2=4$ gives $\rho=(4-n')/[n'(n'-1)]$.
Multiplying by two distinct signs before averaging gives $4\rho=n'\rho+2+4(n'-2)\rho+(n'-2)(n'-3)\eta$, so $\eta=3(n'-8)/[n'(n'-1)(n'-3)]$.
For $b=\sum_i b_i$ and $b_D=\sum_{i\in D}b_i$ we obtain $W'_i=(1-\rho)b_i+\rho b$, $\sum_iW'_i=4b/n'$ and $Q'_D=(\rho-\eta)b_D+\eta b$.
Matching the coefficients of $b_D$ and $b$ gives $\nu=(\eta-\rho)/(1-\rho)=(n'-6)/[(n'-2)(n'-3)]$ and $g=-n'(\eta+3\nu\rho)/4=6/[(n'-3)(n'-2)(n'-1)]$.

\Needspace{4\baselineskip}
Substituting \eqgoto{9} into \eqgoto{11} lets us group terms with equal coefficients. We first take $U$ meeting $I$ in one or two addresses, then $U$ disjoint from $I$.
For a $t$-set $T\subseteq B$, put $H_T=\sum_{R\subset T,\,|R|=j}w_R$ and $D_T=\nu W_T+gH_T$.
For a $j$-set $R\subseteq B$, summing over $t$-sets in $B$ gives
\begin{equation}\label{eq:extension}
 \sum_{T\supset R} H_T=(n'-a)w_R.
\end{equation}
Indeed, $w_R$ occurs $|B|-j$ times. For each member of $R$, the replacement terms sum to $-w_R$ by \eqgoto{8}, since $w$ vanishes on sets meeting $I$.
There are no replacements when $j=0$. Multiplying by $\overline{w_R}$ and summing gives $\|H\|^2=(n'-a)\|w\|^2$, so $a\le n'$.

In particular, $\sum_{T\supset R}D_T=[\nu+(n'-a)g]w_R$.
For $a=2$ write this coefficient as $u=\nu+(n'-2)g=(n'+2)/[(n'-2)(n'-1)]$.
Then $0<u<1$, including $u=2/5$ when $n'=6$ and $\nu=0$.
For distinct $i,k\in I$, substituting \eqgoto{9} into \eqgoto{11} gives two tests.
\begin{equation}\label{eq:tests}
 \begin{aligned}
 U=T+i &: \qquad W_Tp_i=D_T(q-p_i),\\
 U=R+i+k &: \qquad q=p_i+p_k \quad (w_R\ne0).
 \end{aligned}
\end{equation}
Each test in \eqgoto{tests} applies only if $l\in U$ or $l=0$. In the first test,
every other address has coefficient $-D_T$. In the second, the two
displayed addresses have zero coefficient and each other address
has coefficient $-gw_R$. For $a=2$ the second identity is automatic.
Since $V$ is an isometry, $\sum_l\|q(l)\|^2=\|V\sum_{i\in I}v_i\|^2=1$.
We show that $a\ge3$ would force every $q(l)$ to vanish.

First take $l\in I$ and fix $R$ with $w_R\ne0$. If $a\ge3$, the second test with $i=l$ gives
$p_k=q-p_l$ for every $k\ne l$. Summing gives $q-p_l=(a-1)(q-p_l)$, so $q=p_l$.
The first test with $i=l$ and $W_T\ne0$ now gives $q=0$.
If $a=2$, sum the first test for $i=l$
over $T\supset R$. By \eqgoto{extension} we obtain $p_l=u(q-p_l)$.
Next suppose $l=0$ or $l$ belongs to some $R$ with $w_R\ne0$.
Summing the second test over all unordered pairs in $I$ gives $\binom a2 q=(a-1)q$, so $q=0$ for $a\ge3$.
For $a=2$, choose such an $R$ (any $R$ with $w_R\ne0$ if $l=0$). Summing the first test over $T\supset R$ gives $p_i=u(q-p_i)$ for each $i\in I$.
Adding gives $q=uq$. Since $u<1$, $q=0$ and both projections vanish.

It remains to consider $l\in B$ such that $w_R=0$ whenever $l\in R$.
Suppose $q\ne0$. For every $t$-set $T\subseteq B$ containing $l$, summing the first
test over $i\in I$ gives $W_T=(a-1)D_T$.
Solving for $W_T$ gives $W_T=c H_T$ with $c=(a-1)g/[1-(a-1)\nu]$.
Since $a\le n'$, we have $(a-1)(\nu+g)\le(n'-1)(\nu+g)=(n'-4)/(n'-2)<1$, so $0<c<1$.
Put $C=B\setminus\{l\}$. Since $w$ vanishes on sets containing $l$, $W_{R+l}=c w_R$ for every $j$-set $R\subseteq C$.
For a $t$-set $T\subseteq C$, take $U=T+l$ in \eqgoto{11}. By \eqgoto{9} and support on $B$, all coefficients coincide and must vanish since $q(l)\ne0$.
The contributing $t$-sets are $T$ and $R+l$ for $R\subset T$, $|R|=j$. Using $W_{R+l}=cw_R$ gives $\nu W_T+(g+\nu c)H_T=0$.
Yet exchanging the sums over $T$ and $R$ gives
\begin{equation}\label{eq:positive-pairing}
 \sum_{T\subseteq C,\ |T|=t} W_T\overline{H_T}
   =\sum_{R\subseteq C,\ |R|=j}(w_R-W_{R+l})\overline{w_R}
   =(1-c)\|w\|^2>0.
\end{equation}
In particular, $\|H_C\|^2:=\sum_{T\subseteq C,\,|T|=t}|H_T|^2>0$ by \eqgoto{positive-pairing}.
Multiplying $\nu W_T+(g+\nu c)H_T=0$ by $\overline{H_T}$ and summing gives
$0=\nu(1-c)\|w\|^2+(g+\nu c)\|H_C\|^2>0$.
The second term is strictly positive even when $n'=6$ and $\nu=0$.
This contradiction proves $q(l)=0$ off $I$.

\Needspace{4\baselineskip}
Since $q(l)=0$ off $I$, normalization lets us choose $i\in I$ with $q(i)\ne0$.
The first case rules out $a\ge3$, so write $I=\{i,k\}$.
For $l\in B$, knowing $q(l)=0$ alone still allows $p_i(l)=-p_k(l)\ne0$, which would contribute $-\|p_i(l)\|^2$ to \eqgoto{orth}.
To exclude this possibility, first work at $l=i$, where $p_i(i)=u p_k(i)$ with $p_k(i)\ne0$.
For every $t$-set $T\subseteq B$, the first test in \eqgoto{tests} applies since $i\in T+i$.
It gives $(D_T-uW_T)p_k(i)=0$, hence $D_T=uW_T$ for all such $T$.
Since $u-\nu=(n'-2)g$, we obtain $W_T=H_T/(n'-2)$ independently of the second-query address.

We can now rule out cancellation at each $l\in B$.
Some $t$-set $T\subseteq B$ containing $l$ must have $W_T\ne0$.
Otherwise every $w_R$ with $l\in R$ vanishes, so choosing any $R$ with $w_R\ne0$ gives $W_{R+l}=w_R/(n'-2)\ne0$, a contradiction.
For such a $T$, the first test at $l$ with $q(l)=0$ and $D_T=uW_T$ gives $(1+u)W_Tp_i(l)=0$.
Hence $p_i(l)=0$ and $p_k(l)=q(l)-p_i(l)=0$.
Both projections also vanish at $l=0$ by the second case.
At each $l\in I$ the projections are $q(l)/(1+u)$ and $u q(l)/(1+u)$ in some order.
Their inner product is $u\|q(l)\|^2/(1+u)^2$. Summing gives $u/(1+u)^2>0$, contradicting \eqgoto{orth}. Hence $w=0$.
\end{proof}

\Needspace{6\baselineskip}
\section{The last gap and the realizing isometries}\label{app:last}
We first prove the last-gap bound $b\le2w/3$ of Lemma~\ref{lem:last}, where $b$ is the type~II mass of the boundary records and $w$ their accepting mass.
We then verify the isometries used in Section~\ref{sub:construction}.
\begin{proof}
For each scalar coordinate $f$ after $m-1$ queries, we construct a homogeneous degree-$(m-1)$ character sum $G$ agreeing with $f$ on $\mathcal A$.
In the lower component of \eqgoto{6}, consider $v$ times a product of $m-2$ disjoint differences.
Where the product is nonzero, the paired signs cancel. Replacing $v$ by half the sum of the remaining signs thus gives only characters of degree $m-1$.
Nonzero products require at least $m-2$ signs of each kind, so $G$ vanishes for $|v|>2$.
On this support only the layers $v=\pm1$ have accepting parity.
Projection onto this parity class gives
\begin{equation}\label{eq:18}
  \mathbf1_{\mathcal A} f
    =\tfrac12(1+(-1)^{m-1}\chi_{[n]})G,\qquad
  \mathbb E_{\mathrm{unif}}\mathbf1_{\mathcal A}|f|^2
    =\tfrac12\mathbb E_{\mathrm{unif}}|G|^2 .
\end{equation}
The norm identity follows because $|G|^2$ has degree at most $2(m-1)<n$, hence zero correlation with $\chi_{[n]}$.
Apply \eqgoto{18} separately to the two components and use Parseval's identity. The common factor cancels, so each component has the same share of squared coefficient norm as of accepting mass.

Refine the records by all classical choices before the last query and fix a boundary record of positive accepting mass.
Its query input is $f$ times a fixed unit vector.
For each address $i\in[n]$ of positive weight, the reverse degree bound excludes degrees below $m$ in $\mathbf1_{\mathcal A}z_i f$, and parity excludes higher degrees.
If $i\in T$ and $|T|=m-1$, multiplying $\chi_T$ by $z_i$ gives the distinct term $\chi_{T\setminus\{i\}}$ of degree $m-2$.
In \eqgoto{18} no term of $z_i\chi_{[n]}G$ can cancel it. The complementary characters have degree $m+1$ before multiplication by $z_i$ and degree $m$ or $m+2$ afterwards.
Thus $G$ omits every used input address.
The dummy would retain degree $m-1$, and Section~\ref{sub:harmonics} excludes a single input address.
Hence $G$ omits at least two addresses.

Here $\mathbb E$ averages over the cube. Let $\ell$ be the lower component's share of $\mathbb E|G|^2$ and put $S=\sum_i z_i$.
Since $S^2$ is constant on each layer, the two degrees remain orthogonal with this weight.
In each degree the coefficient norm cancels by \eqgoto{layer-norm}, so one generator suffices.
A product of $m-1$ differences leaves two free signs whose sum has second moment two.
A product of $m-2$ differences leaves four independent signs with sum $T=2v$ wherever the pairs differ.
The extra factor $v$ in the lower component gives the ratio $\mathbb E T^4/\mathbb E T^2=(4+6\binom42)/4=10$.
Thus $\mathbb E|SG|^2/\mathbb E|G|^2=2+8\ell$.
To bound this ratio, choose two used addresses $i,k$ and put $S'=S-z_i-z_k$.
On the support of $G$ we have $|S'|\le2$, since otherwise choosing both omitted signs to agree with $S'$ would give $|S|>4$ without changing $G$.
Averaging over $z_i,z_k$ gives $\mathbb E|SG|^2=\mathbb E[(2+(S')^2)|G|^2]\le6\mathbb E|G|^2$.
Hence $2+8\ell\le6$.
By \eqgoto{18}, $\ell$ is also the lower component's share of the accepting mass.
With one query left ($N=2$), we obtain $\ell=3b/(4w)\le1/2$ for the chosen record.
Summing $b\le2w/3$ over records proves the claim, since $b=0$ whenever $w=0$.
\end{proof}

\phantomsection\label{app:maps}We verify the encoding, rotations and last-gap isometry of Section~\ref{sub:construction}.
To implement \eqgoto{20}, work coherently in each subspace labeled by a pair sequence.
Let $u$ be the uniform unit vector on the $2M$ remaining addresses.
For $y\perp u$, $\sum_{a\ne b}|y_b-y_a|^2=4M\|y\|^2$, so $y\mapsto((y_b-y_a)/\sqrt{4M})_{a\ne b}$ is an isometry.
Encode the current coordinate as $u$ and the appended coordinates by the inverse on the $(2M-1)$-dimensional image.
The ranges are orthogonal. Extend this fixed encoding isometrically using extra workspace.
For a nonzero coordinate the remaining signs have mean $\mu$, so $y=(\mu-z_i)_i/\sqrt{2M}$ is orthogonal to $u$.
Its image has entries $(z_a-z_b)/(\sqrt2\,2M)$, the multipliers for appending a pair.
Thus $\|y\|^2=1-\mu^2$ gives the norm identity in \eqgoto{20}.
One phase query sends $u$ to $\mu u-y$ and $y$ to $-(1-\mu^2)u-\mu y$. Undo the encoding, which is independent of $\mu$.
A zero coordinate and its extensions remain zero.

For $t\le m-2$, regroup the continuing outputs of Table~\ref{tab:transition} into the next input rows.
The retained copies of $v g_t$ have total mass $b_N+(w-b_N)/(N-1)^2$.
The remaining mass $(w-b_N)(1-(N-1)^{-2})$ belongs to copies of $g_{t+1}$.
The next inputs require masses $(1-(N-1)^{-2})b_{N-1}$ and $w-(1-(N-1)^{-2})b_{N-1}$ for these polynomials, respectively.
These masses match by \eqgoto{7} whenever $b_{N-1}\le w$, as verified for the prescribed splits in Section~\ref{sub:construction}.
For either polynomial $P$, the mass of $c\otimes P(x)$ is $\|c\|^2\mathbb E_{\mathcal A}\|P(x)\|^2$ for a constant vector $c$.
Since the masses agree and the expectation is positive, the two coefficient vectors have equal norms.
After zero padding, a fixed rotation of the copy labels works on the whole cube.

At the last gap, pair sums mix the two polynomial components, so separate rotations of their copy labels no longer suffice.
At $N=2$ we map the rows of masses $w-b_2,b_2$ to the three families in \eqgoto{19} with masses $a,c,d$ satisfying $a+c+d=w$ and $2c/3+d=b_2$.
For each sequence of $m-2$ ordered pairs, factor out its coordinate of $g_{m-2}/\sqrt{H_{m-2}}$.
For the four remaining signs $z$, compare the column Gram matrices of the old and new maps $z\mapsto Cz$ and $z\mapsto Dz$.
Put $P=\mathbf J_4/4$ and $R=I_4-P$.
Before the change, the appended ordered differences have column Gram matrix $\frac1{32}\sum_{i\ne j}(e_i-e_j)(e_i-e_j)^*=R/4$, since each unordered pair occurs twice.
Also $H_{m-1}=3H_{m-2}/4$.
Thus the two copies of $g_{m-1}$ in Table~\ref{tab:transition} contribute $R/3$ per unit mass, with masses $w-b_2$ and $b_2/4$.
The remaining mass $3b_2/4$ belongs to $v g_{m-2}$.
Where the common factor is nonzero, $v=\sum_{i=1}^4 z_i/2$ has column Gram matrix $P$, giving the combined matrix $(w-3b_2/4)R/3+(3b_2/4)P$.

Divide the families in \eqgoto{19} by $\sqrt2,\sqrt2,\sqrt{12}$, respectively. In the first two, the label factor $1/\sqrt6$ gives coordinates $(z_i\mp z_j)/\sqrt{12}$ for $i<j$.
Their column Gram matrices per unit accepting mass are $R/3$, $R/6+P/2$ and $R/12+3P/4$.
Indeed, summing the outer products of $e_i\pm e_j$ over $i<j$ gives $3I_4\pm(\mathbf J_4-I_4)$, and $(\mathbf J_4-I_4)^2=R+9P$.
The normalization follows from $z^*Pz=1$ and $z^*Rz=3$ on accepting residual inputs.
The middle matrix is a convex combination of the first and third with weights $1/3$ and $2/3$.
Weighting by $a,c,d$ recovers the coefficients $3b_2/4,(w-3b_2/4)/3$ of $P,R$, respectively.
Thus $C^*C=D^*D$ gives equal kernels and an isometry $Cz\mapsto Dz$ on the image of $C$. A zero common factor makes both blocks zero.
Since the sequence labels are orthogonal, the direct sum extends to a single input-independent isometry on the cube.

\Needspace{8\baselineskip}
\pdfbookmark[1]{References}{refs}
\begingroup
\small
\urlstyle{same}

\endgroup
\end{document}